\documentclass[a4paper,11pt]{article}
\usepackage[margin=25mm]{geometry}
\usepackage{authblk}
\usepackage{amsmath,amsthm,amssymb,amsfonts,mathtools}
\usepackage[shortlabels]{enumitem}
\usepackage{graphicx}
\usepackage{microtype}
\usepackage{booktabs}
\usepackage{ytableau}
\usepackage{xcolor}
\usepackage{placeins}
\usepackage{needspace}
\usepackage{tikz}
\usetikzlibrary{arrows.meta,backgrounds,calc,fit,positioning,quantikz2}

\definecolor{DarkRed}{rgb}{0.6471,0.1098,0.1882}
\usepackage[colorlinks,citecolor=DarkRed,linkcolor=DarkRed]{hyperref}
\usepackage[backend=biber,style=alphabetic,isbn=false,url=false,giveninits=true]{biblatex}
\AtEveryBibitem{\clearlist{address}\clearlist{location}\clearlist{publisher}\clearname{editor}\clearfield{series}\clearfield{month}}

\usepackage[nameinlink,capitalise,noabbrev]{cleveref}
\newtheorem{theorem}{Theorem}[section]
\newtheorem{proposition}[theorem]{Proposition}
\newtheorem{lemma}[theorem]{Lemma}
\newtheorem{corollary}[theorem]{Corollary}

\theoremstyle{definition}

\theoremstyle{plain}
\crefname{theorem}{Theorem}{Theorems}
\crefname{proposition}{Proposition}{Propositions}
\crefname{lemma}{Lemma}{Lemmas}
\crefname{corollary}{Corollary}{Corollaries}
\crefname{definition}{Definition}{Definitions}
\crefname{remark}{Remark}{Remarks}
\crefname{example}{Example}{Examples}
\crefname{table}{Table}{Tables}
\crefname{figure}{Figure}{Figures}
\crefname{section}{Section}{Sections}
\crefname{appendix}{Appendix}{Appendices}
\AddToHook{env/proposition/begin}{\crefalias{theorem}{proposition}}
\AddToHook{env/lemma/begin}{\crefalias{theorem}{lemma}}
\AddToHook{env/corollary/begin}{\crefalias{theorem}{corollary}}
\AddToHook{env/definition/begin}{\crefalias{theorem}{definition}}
\AddToHook{env/remark/begin}{\crefalias{theorem}{remark}}
\AddToHook{env/example/begin}{\crefalias{theorem}{example}}

\setlist[itemize]{leftmargin=*,itemsep=0pt,topsep=2pt}
\setlist[enumerate]{leftmargin=*,itemsep=0pt,topsep=2pt}
\providecommand{\Description}[1]{}
\newcommand{\C}{\mathbb{C}}

\newcommand{\id}{\mathbf{1}}
\newcommand{\eps}{\varepsilon}

\providecommand{\ket}[1]{\lvert #1\rangle}
\providecommand{\bra}[1]{\langle #1\rvert}

\providecommand{\ketbra}[2]{\lvert #1\rangle\!\langle #2\rvert}
\providecommand{\proj}[1]{\ketbra{#1}{#1}}

\DeclareMathOperator{\Ind}{Ind}
\DeclareMathOperator{\Res}{Res}
\DeclareMathOperator{\End}{End}
\DeclareMathOperator{\Hom}{Hom}
\DeclareMathOperator{\Span}{span}

\DeclareMathOperator{\cont}{cont}

\newcommand{\Path}{\mathrm{Path}}

\newcommand{\Rrep}{R}
\newcommand{\Eop}{E}
\newcommand{\CGop}{\mathrm{CG}}
\newcommand{\Uind}[1]{U_{\mathrm{Ind},#1}}

\newcommand{\Split}{\mathrm{Split}}

\newcommand{\Rec}{\mathrm{Rec}}

\newcommand{\Vac}{\mathrm{Vac}}

\newcommand{\cH}{\mathcal{H}}

\newcommand{\softO}{\widetilde{\mathrm{O}}}
\newcommand{\abs}[1]{\lvert #1\rvert}
\newcommand{\norm}[1]{\lVert #1\rVert}

\usetikzlibrary{shapes.geometric}
\newcommand{\valctrl}[1]{\control[style={shape=diamond,inner sep=0pt,minimum size=2.1mm}]{}\vqw{#1}}
\pgfaddtoshape{diamond}{%
  \anchor{lstartone}{\pgfpoint{0pt}{-\pgfkeysvalueof{/tikz/commutative diagrams/classical gap}}}%
  \anchor{lendone}{\pgfpoint{0pt}{-\pgfkeysvalueof{/tikz/commutative diagrams/classical gap}}}%
  \anchor{lstarttwo}{\pgfpoint{0pt}{\pgfkeysvalueof{/tikz/commutative diagrams/classical gap}}}%
  \anchor{lendtwo}{\pgfpoint{0pt}{\pgfkeysvalueof{/tikz/commutative diagrams/classical gap}}}}

\title{Quantum Schur transform for the partition algebra}
\author[1,2,3]{Dmitry Grinko}
\author[1,2,3]{M\={a}ris Ozols}

\affil[1]{QuSoft, Amsterdam, The Netherlands}
\affil[2]{Institute for Logic, Language and Computation, University of Amsterdam, The Netherlands}
\affil[3]{Korteweg-de Vries Institute for Mathematics, University of Amsterdam, The Netherlands}
\date{}
\hypersetup{urlcolor=DarkRed,pdftitle={Quantum Schur transform for the partition algebra},pdfauthor={Dmitry Grinko and Maris Ozols}}
\newcommand{\Sch}{U_{\mathrm{Sch}}}
\newcommand{\Ins}{\mathrm{Ins}}
\newcommand{\reg}[1]{\mathsf{#1}}

\begin{document}
\maketitle
\begin{abstract}
Schur--Weyl duality pairs the action of the unitary group on $n$ qudits with the permutations of the qudits, and the quantum Schur transform is the change of basis that separates them.
This transform is a foundational primitive in quantum information and quantum algorithms.
We study the analogous duality for the symmetric group $S_d$ that permutes the $d$ basis states of every qudit simultaneously, whose commutant on $(\C^d)^{\otimes n}$ is the image of the partition algebra $P_n(d)$.
Our first result is a quantum Clebsch--Gordan transform that couples any irreducible representation of $S_d$ to its defining representation on $\C^d$.
It labels multiplicities by removable cells of the input Young diagram and uses $\softO(d^{3/2})$ gates.
Our second result is the Schur transform for $S_d$ and $P_n(d)$, which maps a word of $n$ letters to a standard Young tableau, on which $S_d$ acts, and a vacillating tableau, on which $P_n(d)$ acts.
A cascade of Clebsch--Gordan transforms implements it with $\softO(nd^{3/2})$ gates, and for large alphabets a second circuit on compressed tableaux uses $\softO(n^3)$ gates, where $\softO$ hides polylogarithmic factors.
\end{abstract}

\section{Introduction}
\label{sec:intro}

Schur--Weyl duality relates two actions on a register of qudits: a unitary applied to every qudit simultaneously, and a permutation of the qudits.
Each action generates the commutant of the other, and the \emph{quantum Schur transform} is the change of basis in which the two actions affect separate registers.
Bacon, Chuang and Harrow gave an efficient circuit for it as a cascade of Clebsch--Gordan (CG) transforms, each of which couples one more qudit to an irreducible representation (irrep) of the unitary group~\cite{BaconChuangHarrow2006,BaconChuangHarrow2007}.
Its applications include spectrum estimation, compression and communication protocols~\cite{Harrow2005Thesis}, and spectrum testing~\cite{ODonnellWright2015}.

Subsequent work extended the Schur transform in two directions.
For qudits of large dimension, Krovi proposed a transform based on Fourier transforms over permutation modules~\cite{Krovi2019}, and Burchardt et al.\ corrected its last step and gave a variant of the Bacon--Chuang--Harrow cascade that stores compressed Gelfand--Tsetlin patterns~\cite{BurchardtEtAl2025}.
For other pairs of commuting actions, the mixed Schur transform lets some of the qudits transform under the complex conjugate unitary, so that walled Brauer diagrams replace permutations in the commutant~\cite{Nguyen2023,GrinkoBurchardtOzols2023}; see also~\cite{FeiTimmermanHayden2023}.
A closely related transform is the quantum Fourier transform over the symmetric group, which Beals constructed recursively along the chain of smaller symmetric groups~\cite{Beals1997}.
Its induction step, made explicit in recent constructions~\cite{BruinsmaGrinkoOzols2026,RajakumarRathoreZhou2026}, is our main subroutine.

In this paper we replace the unitary group by its subgroup of permutation matrices.
We regard the basis states of a qudit as the letters of an alphabet and those of the register as words, on which the symmetric group acts by applying the same permutation to every letter.
An operator commutes with all such relabelings exactly when its matrix entries depend only on which letters of the input and output words are equal.
The commutant is therefore spanned by diagrams that are set partitions of the input and output positions, where each block requires its letters to agree.
These diagrams form the \emph{partition algebra}, which Jones and Martin introduced in the study of the Potts model~\cite{Jones1994,Martin1994}; its image on words is exactly this commutant~\cite{HalversonRam2005}.

A Schur transform for this pair is a change of basis after which the symmetric group acts on one register and the partition algebra on another.
Chen et al.\ constructed bases for the irreducible modules of the partition algebra in their work on unitary designs~\cite[Theorem~IV.2]{ChenEtAl2024}.
Foxman, Nehoran and Ding gave quantum Fourier transforms for the partition algebra acting on itself and posed the corresponding Schur transform on words as an open direction~\cite[Section~1.4.1]{FoxmanNehoranDing2026}.
The natural strategy is that of Bacon, Chuang and Harrow: add one letter at a time, using a CG transform that couples an irrep of the symmetric group to its defining permutation representation on a single letter.
In contrast to the unitary case, this coupling is not multiplicity-free: the same irrep can occur several times in the product, and the transform has to choose a basis among its copies.
Harrow's CG transform for general finite groups stores each multiplicity as a vector in an invariant subspace rather than as a computational label~\cite[Section~8.1.3]{Harrow2005Thesis}.
The same coupling governs each query to the Fourier-basis compressed oracle for random permutations, where its efficient implementation was left open~\cite{GrinkoYoshida2025}.

\begin{center}
\textit{Is there an efficient quantum circuit for the Schur transform of the symmetric group and the partition algebra, and can its cost be made polylogarithmic in the size of the alphabet?}
\end{center}

\subsection{Main results}
\label{sec:results}

We answer both parts of this question in the affirmative.
\Cref{thm:cg,thm:main} state our two results formally, and \cref{tab:resources} lists the resources of every circuit.
The bounds below hold up to factors polylogarithmic in the word length, the alphabet size and the inverse error.

\paragraph{Clebsch--Gordan transform.}
Our first result is a unitary that couples an arbitrary irrep of the symmetric group to its defining representation and decomposes the product into irreps, with an explicit label for each copy (\cref{sec:letter}).
Irreps of the symmetric group correspond to Young diagrams: restricting an irrep to the subgroup that fixes one letter removes a cell from its diagram, and inducing back adds a cell.
The intermediate diagram labels the copy.
The letter controls the action of a permutation on the tableau register, turning the product into an induced representation (\cref{fig:l-step}).
The induction step of the Fourier transform then decomposes this representation.
Storing a tableau as its full sequence of diagrams gives a gate count and depth quadratic in the alphabet size (\cref{sec:full-path-app}).
Storing the coordinates of its cells and performing Beals's induction step with oblivious amplitude amplification~\cite{RajakumarRathoreZhou2026} lowers the exponent to three halves (\cref{sec:coordinates}).
Both circuits use linearly many ancilla qubits.

\paragraph{Schur transform for the partition algebra.}
Starting from the trivial representation, we couple one letter at a time (\cref{sec:cascade}).
The symmetric group acts on the final standard Young tableau, and the partition algebra acts on the sequence of diagrams visited along the way, called a vacillating tableau.
The cascade uses one CG transform per letter and reuses the same ancillas.

For large alphabets we give a second circuit for the same unitary (\cref{sec:compressed}).
It stores only the cells below the first row and makes two passes over the word.
The first pass relabels the letters, and the second merges long runs of first-row rotations into trees of logarithmic depth.
The gate count and depth are cubic in the word length and the ancilla count is linear, with only a polylogarithmic dependence on the alphabet size.

\paragraph{Lean formalization.}
We formalized the algebraic statements of \cref{thm:cg,thm:main} in Lean~4 with Mathlib as \texttt{cg\_spec} and \texttt{schur\_spec}.
The proofs cover the ideal circuits on encoded inputs, including the two-pass circuit and \cref{cor:compressed-cg}.
Qubit encodings, arithmetic, gate synthesis and the asymptotic resource bounds lie outside the formalization.
The proofs and a guide to the paper are at \url{https://github.com/dgrinko/partition-schur-transform}.

\paragraph{Related work.}
Halverson and Ram showed that the Jucys--Murphy elements of the partition algebra have an eigenbasis indexed by vacillating tableaux~\cite{HalversonRam2005}, and Enyang gave explicit seminormal matrices~\cite{Enyang2013Seminormal}.
\Cref{sec:properties} shows that our basis is adapted to the same chain of algebras.
Our CG transform covers only the defining representation: for two general irreps the multiplicities are Kronecker coefficients, and whether they count natural combinatorial objects is a long-standing open question~\cite{BravyiEtAl2024}.
Partition diagrams also span the permutation-equivariant linear layers of machine learning~\cite{MaronEtAl2019,PearceCrump2024,GodfreyEtAl2023}, which our transform block-diagonalizes.

\section{Notation and background}
\label{sec:notation}

\paragraph{Words and Young diagrams.}
For $n,d\ge1$, the words $i_1\cdots i_n$ over the alphabet $[d]=\{1,\ldots,d\}$ label the basis states of $\cH_{d,n}=(\C^d)^{\otimes n}$.
The symmetric group $S_d$ acts on a letter by its \emph{defining representation} $\rho_{d,1}(\pi)\ket i=\ket{\pi(i)}$ and on words by $\rho_{d,n}=\rho_{d,1}^{\otimes n}$, which relabels every letter.
A unitary $U$ \emph{intertwines} representations $\rho$ and $\rho'$ if $U\rho(g)=\rho'(g)U$ for all $g$.

We write $\lambda\vdash m$ for a partition $\lambda=(\lambda_1\ge\lambda_2\ge\cdots)$ of $m$ and identify it with its Young diagram, which has $\lambda_r$ cells in row $r$.
The partitions of $m$ label the irreps of $S_m$~\cite{Sagan2001}; we write $\Rrep_\lambda$ for the irrep labeled by $\lambda$, $V_\lambda$ for its space and $d_\lambda=\dim V_\lambda$, with $d_\varnothing=1$.
We write $\alpha\to\beta$ if $\beta$ is obtained from $\alpha$ by adding or removing one cell; the sizes of the two diagrams, which we always specify, determine which.
We regard $S_{m-1}$ as the subgroup of $S_m$ that fixes $m$.
By the branching rule, restricting $V_\lambda$ to $S_{m-1}$ gives one copy of $V_\alpha$ for each $\alpha\vdash m-1$ with $\lambda\to\alpha$, and inducing $V_\alpha$ to $S_m$ gives one copy of $V_\mu$ for each $\mu\vdash m$ with $\alpha\to\mu$.
The defining representation is the permutation representation of $S_d$ on the cosets of $S_{d-1}$, so for $\lambda\vdash d$ the tensor identity and the branching rule give~\cite[Section~2]{BenkartHalverson2019}
\begin{equation}
  V_\lambda\otimes\C^d\;\cong\;\Ind_{S_{d-1}}^{S_d}\Res_{S_{d-1}}^{S_d}V_\lambda
  \;\cong\;\bigoplus_{\substack{\nu\vdash d-1\\\lambda\to\nu}}\ \bigoplus_{\substack{\mu\vdash d\\\nu\to\mu}}V_\mu .
  \label{eq:ind-res}
\end{equation}
Hence $V_\mu$ occurs in $V_\lambda\otimes\C^d$ once for every element of the set $B_{\lambda\mu}=\{\nu\vdash d-1:\lambda\to\nu\to\mu\}$.
If $\mu\ne\lambda$, this set is empty or equals $\{\lambda\cap\mu\}$, whereas $B_{\lambda\lambda}$ has one element for each removable cell of $\lambda$.
For example, $V_{(2,1)}\otimes\C^3$ contains two copies of $V_{(2,1)}$, labeled by $(2)$ and $(1,1)$ (\cref{sec:cg-examples}).

\paragraph{Young's orthogonal basis.}
A standard Young tableau of shape $\lambda\vdash m$ is a filling of the cells of $\lambda$ with $1,\ldots,m$ that increases along rows and down columns, or equivalently a path $P=(\varnothing=P_0\to P_1\to\cdots\to P_m=\lambda)$ of diagrams, where $P_j$ consists of the cells with entries at most $j$.
We write $\Path(\lambda)$ for the set of these paths and use the capital letters $P,Q,S,T$ for them.
The vectors $\ket P$ with $P\in\Path(\lambda)$ form Young's orthogonal basis of $V_\lambda$, in which the transposition $s_j=(j,j+1)$ changes only the diagram $P_j$ of a path, see~\eqref{eq:young}.
For $\alpha\vdash m-1$ with $\alpha\to\lambda$ and $P\in\Path(\alpha)$, let $\ket{P\to\lambda}$ denote the basis vector of $V_\lambda$ whose path is $P$ followed by the step $\alpha\to\lambda$.
The generators $s_1,\ldots,s_{m-2}$ of $S_{m-1}$ act only on the prefix $P$, so
\begin{equation}
  \Rrep_\lambda(g)\ket{P\to\lambda}
    =\sum_{Q\in\Path(\alpha)}\bra Q\Rrep_\alpha(g)\ket P\,\ket{Q\to\lambda},
    \qquad g\in S_{m-1}.
  \label{eq:prefix-action}
\end{equation}

\paragraph{The induced transform.}
The cycles $t^{(m)}_i=s_is_{i+1}\cdots s_{m-1}$ with $i\in[m]$, where $t^{(m)}_m=e$, represent the left cosets of $S_{m-1}$ in $S_m$.
Products of permutations act from right to left, so $t_i^{(m)}(m)=i$, and we abbreviate $t_i=t_i^{(d)}$.
For $\alpha\vdash m-1$ we realize the induced representation $\Ind_{S_{m-1}}^{S_m}V_\alpha$ on $V_\alpha\otimes\C^m$, where $\ket{P,i}=\ket P\otimes\ket i$ stands for the vector $\ket P$ attached to the coset of $t_i^{(m)}$.
A permutation $\pi\in S_m$ then acts by
\begin{equation}
  \pi\cdot\ket{P,i}=\Rrep_\alpha(h)\ket P\otimes\ket{\pi(i)},
  \qquad h=\bigl(t^{(m)}_{\pi(i)}\bigr)^{-1}\pi\,t^{(m)}_i ,
  \label{eq:ind-action}
\end{equation}
where $h$ fixes $m$ and therefore lies in $S_{m-1}$.
The \emph{induced transform} decomposes this representation into irreps.
It is the induction step of the Fourier transform over the symmetric group~\cites[Definition~3.6 and Lemma~4.5]{BruinsmaGrinkoOzols2026}[Definition~3.2]{BruinsmaEtAlToolbox2026} and is given by
\begin{equation}
  \Uind{m}^\alpha\ket{P,i}=
   \bigoplus_{\substack{\mu\vdash m\\\alpha\to\mu}}\sqrt{\frac{d_\mu}{m\,d_\alpha}}\;
       \Rrep_\mu\bigl(t_i^{(m)}\bigr)\ket{P\to\mu}.
  \label{eq:uind-matrix}
\end{equation}

\paragraph{Vacillating tableaux and the partition algebra.}
A \emph{vacillating tableau} of length $n$ and shape $\lambda\vdash d$ is a path that alternately removes and adds a cell~\cite[Definition~2.12]{BenkartHalverson2019},
\begin{equation}
  H=(\lambda^{(0)}\to\nu^{(1)}\to\lambda^{(1)}\to\cdots\to\nu^{(n)}\to\lambda^{(n)}),
  \qquad \lambda^{(0)}=(d),\quad \lambda^{(n)}=\lambda ,
  \label{eq:history}
\end{equation}
with $\lambda^{(r)}\vdash d$ and $\nu^{(r)}\vdash d-1$.
We write $\Vac_{d,n}(\lambda)$ for the set of these paths and $\C^B$ for the Hilbert space with orthonormal basis $\{\ket b:b\in B\}$.
The partition algebra $P_n(d)$ has a basis of diagrams, the set partitions $\sigma$ of the $2n$ points $\{1,\ldots,n,1',\ldots,n'\}$.
To multiply $\sigma\tau$, stack $\sigma$ above $\tau$ and identify each primed point of $\sigma$ with the corresponding unprimed point of $\tau$~\cite{HalversonRam2005}.
Keep the induced partition of the outer points and multiply it by $d$ for each connected component confined to the middle.
A diagram $\sigma$ acts on $\cH_{d,n}$ by the matrix $T_\sigma$ whose entry $\bra{j_1,\ldots,j_n}T_\sigma\ket{i_1,\ldots,i_n}$ is $1$ if the letters are constant on every block of $\sigma$, where the points $k$ and $k'$ carry $j_k$ and $i_k$, and $0$ otherwise.
The matrices $T_\sigma$ span the \emph{commutant} of $\rho_{d,n}$, the algebra of operators that commute with every $\rho_{d,n}(\pi)$, and $P_n(d)$ acts faithfully exactly when $d\ge2n$~\cite{HalversonRam2005,BenkartHalverson2019}; see \cref{lem:commutant}.

\paragraph{Circuits and their cost.}
We count Clifford+$T$ gates in uniform circuits, which a classical algorithm writes down in time polynomial in their size.
Two-qubit gates may act on any pair of qubits.
We bound the depth by a serial schedule, and the \emph{ancilla qubits} are those in use beyond the input and output registers.
Let $J_{\rm in}$ and $J_{\rm out}$ embed the input and output spaces into the circuit registers, with all ancilla and padding qubits set to $\ket0$.
A circuit $\widetilde U$ implements $U$ with error $\eps\in(0,1)$ if $\norm{\widetilde U J_{\rm in}-J_{\rm out}U}_{\rm op}\le\eps$.
This bound includes any amplitude left outside the prescribed output encoding.
Errors add under composition, even when gates reuse ancillas, since we can replace the ideal gates by their implementations starting from the last gate.
Each replacement then acts on an ideal input, and the subsequent circuit preserves the norm of the error.
We write $\softO(\cdot)$ to hide factors polynomial in $\log(2nd/\eps)$, including the cost of synthesizing rotations~\cite{DawsonNielsen2006}, with $n=1$ for the CG transform.

\section{Clebsch--Gordan transform for the defining representation}
\label{sec:letter}

\begin{figure}[t]
\centering
\tikzset{rrectangle phase/.append style={sharp corners}}
\begin{quantikz}[row sep=0.35cm,column sep=0.42cm,classical gap=0.05cm,wire types={b,q},
  execute at end picture={
    \path (group\tikzcdmatrixname-1-7.west |- \tikzcdmatrixname-1-7.center) coordinate (tA)
          (group\tikzcdmatrixname-1-7.east |- \tikzcdmatrixname-2-7.center) coordinate (tB);
    \draw[white,line width=4pt,shorten <=0.6pt,shorten >=0.6pt] (tA) to[out=0,in=180] (tB);
    \draw[line width=0.1cm+0.8pt] (tA) to[out=0,in=180] (tB);
    \draw[white,line width=0.1cm-0.8pt] (tA) to[out=0,in=180] (tB);
    \draw[thick] (tA) to[out=0,in=180] (tB);}]
 \lstick{$\ket{P}_{\reg{T}}$} & \slice[style=black!45,label style={pos=1,anchor=north}]{(a)} & \gate{\Rrep_\lambda(t_i^{-1})}\slice[style=black!45,label style={pos=1,anchor=north}]{(b)}
 & \gate[2]{\Split}\slice[style=black!45,label style={pos=1,anchor=north}]{(c)}
 & \gate{\Uind{d}^{\nu}}\slice[style=black!45,label style={pos=1,anchor=north}]{(d)} & \valctrl{1} & \permute{2,1} & \rstick{$\ket{\xi}_{\reg{H}}$}\setwiretype{q} \\
 \lstick{$\ket{i}_{\reg{X}}$} & & \valctrl{-1} & & \valctrl{-1} & \gate{\Rec} & & \rstick{$\ket{Q}_{\reg{T}}$}\setwiretype{b}
\end{quantikz}
\caption{The CG transform~\eqref{eq:cg-factorization} runs from (a) to (d), and the Schur cascade adds $\Rec$.
Only $\Eop_\lambda$ and $\Uind{d}^\nu$ can mix amplitudes.
The gates $\Split$ and $\Rec$ relabel basis states reversibly, without measuring them.
A diamond selects a gate by the value on its wire, and triple lines carry tableaux.}
\label{fig:l-step}
\end{figure}
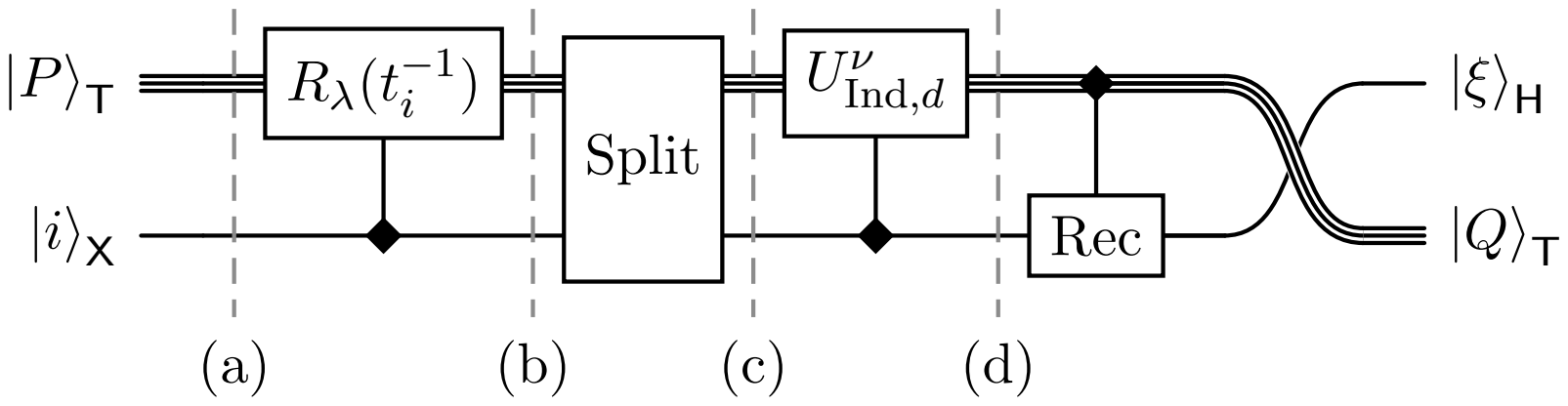

Fix $\lambda\vdash d$.
We construct a unitary $\CGop^\lambda$ that realizes the decomposition~\eqref{eq:ind-res} in Young's orthogonal bases and outputs the multiplicity label $\nu$.
Up to a reversible relabeling of basis states, the circuit has just two steps (\cref{fig:l-step}).
First, the letter $i\in[d]$ in register $\reg X$ controls the action of $t_i^{-1}$ on the tableau $P\in\Path(\lambda)$ in register $\reg T$,
\begin{equation}
  \Eop_\lambda\ket{P}_{\reg T}\ket{i}_{\reg X}=\Rrep_\lambda(t_i^{-1})\ket{P}_{\reg T}\ket{i}_{\reg X}.
  \label{eq:E-def}
\end{equation}
In Young's basis, the last step $\nu\to\lambda$ of each resulting path already identifies the summand $V_\nu$ in the restriction to $S_{d-1}$ by~\eqref{eq:prefix-action}.
The relabeling $\Split$ makes $\nu$ available as a control and groups the prefix $T$ with the letter $i$,
\begin{equation}
  \Split\,\ket{T\to\lambda}_{\reg T}\ket{i}_{\reg X}
    =\ket{T,i}_{\reg T}\ket{\lambda,\nu}_{\reg X},
    \qquad T\in\Path(\nu),\quad\lambda\to\nu .
  \label{eq:split}
\end{equation}
In the full-path encoding this only renames wires (\cref{sec:full-path}).
In the coordinate and compressed encodings we use reversible arithmetic to extract the row of the cell removed from $\lambda$ (\cref{sec:coordinates,sec:two-passes}).
We allow padding in $\reg X$ to hold the labels.

The second step applies the induced transform $\Uind{d}^\nu$ of~\eqref{eq:uind-matrix} to $\ket{T,i}$, giving
\begin{equation}
  \CGop^\lambda=\Bigl(\,\sum_{\substack{\nu\vdash d-1\\\lambda\to\nu}} \bigl(\Uind{d}^\nu\bigr)_{\reg T}\otimes\proj{\lambda,\nu}_{\reg X}\Bigr)\,\Split\;\Eop_\lambda .
  \label{eq:cg-factorization}
\end{equation}

\begin{theorem}[Clebsch--Gordan transform]
\label{thm:cg}
Let $\lambda\vdash d$.
The operator $\CGop^\lambda$ of~\eqref{eq:cg-factorization} is a unitary
\begin{equation}
   \CGop^\lambda\colon V_\lambda\otimes\C^d
      \longrightarrow\bigoplus_{\mu\vdash d}V_\mu\otimes\C^{B_{\lambda\mu}}
   \label{eq:local-map}
\end{equation}
that intertwines $\Rrep_\lambda\otimes\rho_{d,1}$ with $\bigoplus_\mu\Rrep_\mu\otimes\id$, so that $S_d$ acts on the output tableau and fixes $\nu$.
For every $0<\eps<1$, two circuits implement $\CGop^\lambda$ with error $\eps$, controlled by $\lambda$, with $\softO(d)$ ancilla qubits:
(a)~the full-path circuit of \cref{sec:full-path-app}, with gate count and depth $\softO(d^2)$, and
(b)~Beals induction with oblivious amplitude amplification (OAA) in \cref{sec:coordinates}, with $\softO(d^{3/2})$ for both.
\end{theorem}

\begin{proof}[Proof of correctness]
We follow a permutation $\pi\in S_d$ through the cuts (a)--(d) of \cref{fig:l-step}.

\emph{From (a) to (b): the product becomes an induced representation.}
At cut~(a), $\pi$ acts by $\Rrep_\lambda(\pi)\otimes\rho_{d,1}(\pi)$.
Let $h=t_{\pi(i)}^{-1}\,\pi\,t_i\in S_{d-1}$, as in~\eqref{eq:ind-action}.
Since $t_{\pi(i)}^{-1}\pi=h\,t_i^{-1}$,
\begin{equation}
  \Eop_\lambda\bigl(\Rrep_\lambda(\pi)\otimes\rho_{d,1}(\pi)\bigr)\ket P\ket{i}
  =\Rrep_\lambda\bigl(t_{\pi(i)}^{-1}\pi\bigr)\ket P\ket{\pi(i)}
  =\Rrep_\lambda(h)\,\Rrep_\lambda(t_i^{-1})\ket P\ket{\pi(i)} .
  \label{eq:E-intertwines}
\end{equation}
Hence, at cut~(b), $\pi$ maps the letter $i$ to $\pi(i)$ and acts on the tableau only through $h\in S_{d-1}$.
By~\eqref{eq:ind-action}, this is the representation induced from the restriction of $V_\lambda$ to $S_{d-1}$, as in~\eqref{eq:ind-res}.

\emph{From (b) to (c): the last step of the path labels the restriction.}
Write a tableau at cut~(b) as $T\to\lambda$ with $T\in\Path(\nu)$.
By~\eqref{eq:prefix-action}, $h$ preserves the last step $\nu\to\lambda$ and acts on the prefix $T$ by $\Rrep_\nu(h)$.
After the gate $\Split$, the registers therefore hold the pair $(\lambda,\nu)$, which $\pi$ leaves unchanged, and a vector $\ket{T,i}$ on which $\pi$ acts as in~\eqref{eq:ind-action} with $m=d$ and $\alpha=\nu$: the space at cut~(c) is the direct sum of the induced representations $\Ind_{S_{d-1}}^{S_d}V_\nu$ over all $\nu$ with $\lambda\to\nu$.

\emph{From (c) to (d): the induced transform decomposes each summand.}
For any $m$ and $\alpha\vdash m-1$, combining~\eqref{eq:ind-action}, \eqref{eq:uind-matrix} and~\eqref{eq:prefix-action} with the relation $t^{(m)}_{\pi(i)}h=\pi\,t^{(m)}_i$ gives
\begin{equation}
  \Uind{m}^\alpha\bigl(\pi\cdot\ket{T,i}\bigr)
  =\bigoplus_{\mu}\sqrt{\frac{d_\mu}{m\,d_\alpha}}\;
     \Rrep_\mu\bigl(t^{(m)}_{\pi(i)}h\bigr)\ket{T\to\mu}
  =\Bigl(\bigoplus_{\mu}\Rrep_\mu(\pi)\Bigr)\Uind{m}^\alpha\ket{T,i},
  \label{eq:U-intertwines}
\end{equation}
where $\mu$ ranges over the diagrams of size $m$ with $\alpha\to\mu$.
For $m=d$ and $\alpha=\nu$ this shows that, at cut~(d), $\pi$ acts on the output tableau by $\Rrep_\mu(\pi)$ and fixes $(\lambda,\nu)$, and the labels that accompany a given shape $\mu$ form the set $B_{\lambda\mu}$.

\emph{Unitarity.}
The gate $\Eop_\lambda$ applies a unitary to the tableau for each letter, $\Split$ is a bijection between orthonormal bases, and the induced transform is unitary (\cref{lem:induced-unitary}).
\end{proof}

Both circuits of \cref{thm:cg} have a cost polynomial in $d$; for diagrams with few cells below the first row, \cref{cor:compressed-cg} gives a third circuit, whose cost is polylogarithmic in $d$.

\section{Schur transform for the partition algebra}
\label{sec:cascade}

\begin{figure}[t]
\centering
\input{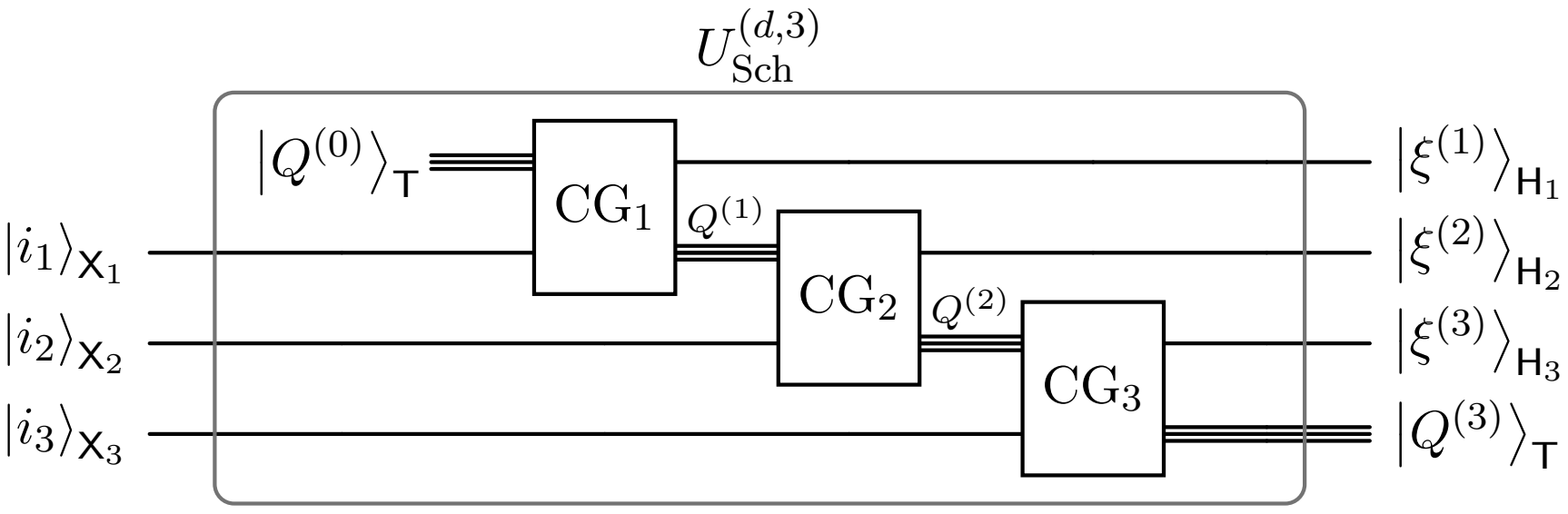}
\caption{The cascade~\eqref{eq:cg-cascade} for three letters, drawn in the layout of~\cite{BurchardtEtAl2025}.}
\label{fig:cg-cascade}
\end{figure}

We now couple the letters of a word one at a time (\cref{fig:cg-cascade}).
The tableau register $\reg T$ starts in the unique tableau $Q^{(0)}$ of shape $(d)$, which spans the trivial representation of $S_d$.
Step $r$ couples the current tableau of shape $\lambda$ to the letter $i_r$ in register $\reg X_r$.
At cut~(d) of \cref{fig:l-step}, the CG transform is complete.
The tableau has shape $\mu$ and $\reg X_r$ holds $(\lambda,\nu)$ with $\nu\in B_{\lambda\mu}$.
Keeping these pairs for all $r$ together with the final shape would already give the entire vacillating tableau~\eqref{eq:history}.

We use $\Rec$ only to store this history more compactly.
Like $\Split$, it is a reversible relabeling of basis states.
Controlled by the output shape $\mu$, it replaces $(\lambda,\nu)$ by a \emph{record} of the rows of the removed and added cells,
\begin{equation}
   \xi(\lambda,\nu,\mu)=\bigl(\operatorname{row}(\lambda\setminus\nu),
            \operatorname{row}(\mu\setminus\nu)\bigr).
   \label{eq:row-record}
\end{equation}
We rename the register holding this record from $\reg X_r$ to $\reg H_r$.
To decode $\xi=(a,b)$, remove the last cell of row $b$ from $\mu$ to recover $\nu$, then add a cell to row $a$ of $\nu$ to recover $\lambda$.
Starting from the final shape, we can thus recover the entire path by reading the records in reverse order.

With $E_r=\bigoplus_\lambda\Eop_\lambda$ acting on $\reg T$ and $\reg X_r$, step $r$ and the cascade are
\begin{equation}
  \CGop_r=\Rec\,\Bigl(\bigoplus_{\substack{\lambda\vdash d,\,\nu\vdash d-1\\\lambda\to\nu}}\Uind{d}^{\nu}\Bigr)\,\Split\, E_r,
  \qquad
  \Sch^{(d,n)}=\CGop_n\cdots\CGop_1 .
  \label{eq:cg-cascade}
\end{equation}

\begin{theorem}[Schur transform for the partition algebra]
\label{thm:main}
The cascade~\eqref{eq:cg-cascade} is a unitary
\begin{equation}
  \Sch^{(d,n)}\colon \cH_{d,n}
  \longrightarrow\bigoplus_{\substack{\lambda\vdash d\\d-\lambda_1\leq n}}
       V_\lambda\otimes\C^{\Vac_{d,n}(\lambda)}
  \qquad(d,n\ge1),
  \label{eq:main-map}
\end{equation}
which maps $\rho_{d,n}(\pi)$ to $\bigoplus_\lambda\Rrep_\lambda(\pi)\otimes\id$ for every $\pi\in S_d$ and the image of the partition algebra $P_n(d)$ onto $\bigoplus_\lambda\id_{V_\lambda}\otimes\End(\C^{\Vac_{d,n}(\lambda)})$.
For every $0<\eps<1$, the three circuits for $\Sch^{(d,n)}$ in \cref{tab:resources} implement it with error $\eps$ and the stated resources: two cascades of the circuits of \cref{thm:cg}, for small alphabets, and the two-pass circuit, whose cost is polylogarithmic in $d$.
\end{theorem}

\begin{table}[t]
\centering
\begin{tabular}{@{}llccc@{}}
\toprule
Transform & Circuit & Gates & Depth & Ancillas\\
\midrule
$\CGop^\lambda$ & Full-path circuit (\cref{sec:full-path-app}) & $\softO(d^2)$ & $\softO(d^2)$ & $\softO(d)$\\
(\cref{thm:cg}) & Beals induction with OAA (\cref{sec:coordinates}) & $\softO(d^{3/2})$ & $\softO(d^{3/2})$ & $\softO(d)$\\
\midrule
$\Sch^{(d,n)}$ & Full-path cascade (\cref{sec:full-path-app}) & $\softO(nd^2)$ & $\softO(nd^2)$ & $\softO(d)$\\
(\cref{thm:main}) & Beals induction with OAA (\cref{sec:coordinates}) & $\softO(nd^{3/2})$ & $\softO(nd^{3/2})$ & $\softO(d)$\\
 & Two-pass circuit (\cref{sec:compressed}) & $\softO(n^3)$ & $\softO(n^3)$ & $\softO(n)$\\
\bottomrule
\end{tabular}
\caption{Resources of our circuits for words of $n$ letters over an alphabet of size $d$.}
\label{tab:resources}
\end{table}

\begin{proof}
\emph{Unitarity and the action of $S_d$.}
We show by induction on $r$ that $\Sch^{(d,r)}$ is a unitary of the form~\eqref{eq:main-map} that maps $\rho_{d,r}(\pi)$ to $\bigoplus_\lambda\Rrep_\lambda(\pi)\otimes\id$.
For $r=0$ the tableau of shape $(d)$ spans the trivial representation.
Suppose that the claim holds for $r-1$.
Since $\rho_{d,r}=\rho_{d,r-1}\otimes\rho_{d,1}$, within the sector of each vacillating tableau $H$ of shape $\lambda$ a permutation $\pi$ acts on the tableau and the letter $i_r$ as $\Rrep_\lambda(\pi)\otimes\rho_{d,1}(\pi)$.
By \cref{thm:cg}, step $r$ maps this sector unitarily onto one copy of $V_\mu$ for each $\mu$ and each $\nu\in B_{\lambda\mu}$, on which $\pi$ acts by $\Rrep_\mu(\pi)$.
Appending $\nu$ and $\mu$ to $H$ produces every element of $\Vac_{d,r}(\mu)$ exactly once, and the record~\eqref{eq:row-record} stores the appended pair reversibly.

\emph{Shapes and the commutant.}
By \cref{lem:shapes}, the set $\Vac_{d,n}(\lambda)$ is nonempty exactly when $d-\lambda_1\le n$.
The matrices $T_\sigma$ span the commutant of $\rho_{d,n}$ (\cref{lem:commutant}), and by Schur's lemma the commutant of $\bigoplus_\lambda\Rrep_\lambda\otimes\id$ is $\bigoplus_\lambda\id_{V_\lambda}\otimes\End(\C^{\Vac_{d,n}(\lambda)})$.

\emph{Cost.}
The first two circuits apply a circuit of \cref{thm:cg} with error $\eps/n$ to each letter, followed by the gate $\Rec$, which compares the rows of two diagrams with $\softO(d)$ gates.
The errors add up to at most $\eps$, the gate count and depth of \cref{thm:cg} are multiplied by $n$, and all steps share their ancilla qubits.
With the tableau and the records, they act on $\softO(d^2+n)$ and $\softO(d+n)$ qubits, respectively.
\Cref{sec:compressed} constructs the two-pass circuit and proves its bounds.
\end{proof}

\section{Applications}
\label{sec:applications}

\subsection{Efficient simulation of random permutations}
\label{sec:simulation}

How efficiently can we simulate $t$ quantum queries to the \emph{same} uniformly random permutation $\pi\in S_d$ without storing its table?
The algorithm can interleave arbitrary operations with calls to $\ket i\mapsto\ket{\pi(i)}$ and its inverse.

The Fourier approach~\cites[Appendix~E]{GrinkoYoshida2025}[Section~4]{FoxmanEtAl2026} purifies the choice of $\pi$ in a basis indexed by pairs of standard tableaux $P,Q$ of the same shape $\lambda$,
\begin{equation}
  \ket{P,Q}\ \longleftrightarrow\
  \sqrt{\frac{d_\lambda}{d!}}\sum_{\pi\in S_d}
    \bra Q\Rrep_\lambda(\pi)\ket P\,\ket\pi .
  \label{eq:permutation-memory}
\end{equation}
The uniform superposition corresponds to the unique pair of shape $(d)$.
For a forward query, $\CGop^\lambda$ couples $P$ to the input letter, producing a tableau $P'$ of shape $\mu$ and a label $\nu\in B_{\lambda\mu}$.
Since $B_{\lambda\mu}=B_{\mu\lambda}$, applying $(\CGop^\mu)^\dagger$ to $Q$ and the same $\nu$ gives a tableau $Q'$ of shape $\mu$ and the output letter.
The factor $\sqrt{d_\lambda/d_\mu}$ in~\eqref{eq:reciprocity} accounts for the change of normalization.
For an inverse query we swap the tableaux before and after the update since $\Rrep_\lambda(\pi^{-1})=\Rrep_\lambda(\pi)^\top$.

Each query moves at most one cell, so after $s$ queries $d-\lambda_1\le K_s=\min\{s,d-1\}$.
Using \cref{cor:compressed-cg} with cutoffs $K_s$ and $K_{s+1}$ for the forward and adjoint CG transforms would cost $\softO((s+1)^3)$ gates for the next query.
At precision $\eps/(2t)$ per transform, the costs sum to $\softO(t^4)$ gates and the errors to at most $\eps$.
We leave open whether one can update the tableaux directly in $\softO(s+1)$ gates per query, avoiding the conversion back to words in \cref{fig:compressed-cycle}.

\subsection{Representation-theoretic multiplicities}
\label{sec:multiplicities}

Let $\Pi_W$ project orthogonally onto an $S_d$-invariant subspace $W\subseteq\cH_{d,n}$.
Since $\Pi_W$ commutes with the action of $S_d$, \cref{thm:main} gives
\begin{equation}
  \Sch^{(d,n)}\Pi_W\bigl(\Sch^{(d,n)}\bigr)^\dagger
  =\bigoplus_\lambda \id_{V_\lambda}\otimes M_\lambda,
  \qquad
  \operatorname{rank} M_\lambda=\dim\Hom_{S_d}(V_\lambda,W).
  \label{eq:multiplicity-projector}
\end{equation}
To measure $M_\lambda$ on the vacillating tableau, append a fixed standard tableau of shape $\lambda$ and apply the inverse Schur transform.
Perform the projective measurement $\{\Pi_W,\id-\Pi_W\}$ and apply the Schur transform again.
The standard tableau returns unchanged, and each copy of $V_\lambda$ contributes one to the rank.

For $W\cong V_\alpha\otimes V_\beta$ with $\alpha,\beta\vdash d$, this rank is the Kronecker coefficient $g(\alpha,\beta,\lambda)$~\cite{BravyiEtAl2024,IkenmeyerSubramanian2025}.
Set $a=d-\alpha_1$ and $b=d-\beta_1$.
By \cref{lem:shapes}, we can embed the two factors in blocks of $a$ and $b$ letters by fixing vacillating tableaux ending at $\alpha$ and $\beta$, respectively.
An empty block carries the trivial irrep, and $g=0$ if $d-\lambda_1>a+b$.
To test membership in $W$, apply the Schur transform to each block, write the joint test for the two paths into a single flag qubit and undo both transforms.
Measuring only the flag preserves coherence within each outcome.
On compressed tableaux the entire measurement to precision $\eps$ costs $\softO((a+b+1)^3)$ gates by \cref{thm:main}.
\Cref{sec:cg-examples} shows how one copy can be a superposition of paths.

For restriction coefficients, take $W$ to be the Weyl module of $\mathrm{GL}(d)$ of shape $\eta\vdash n$ with at most $d$ rows, restricted to permutation matrices.
Apply the ordinary Schur transform~\cite{BurchardtEtAl2025}, test for a fixed $S_n$ tableau of shape $\eta$ and undo the transform.
This selects one copy of $W$.
Our transform replaces the Fourier transform over $S_d$ in~\cite[Example~A.7 of the full version]{ChristandlEtAl2026}, so both changes of basis cost only polylogarithmically many gates in $d$ for fixed $n$.

For a maximally mixed input on $W$, we observe $\lambda$ with probability $d_\lambda\operatorname{rank}M_\lambda/\dim W$~\cite{LaroccaHavlicek2025}.
Sampling alone can therefore miss a nonzero multiplicity.
For example, the trivial irrep occurs once in $V_\alpha\otimes V_\alpha$ by Schur's lemma and self-duality, yet its probability is only $1/d_\alpha^2$.

\section*{Acknowledgements}
We thank Martin Larocca, Barak Nehoran and Ben Foxman for useful discussions.
Both authors were supported by the Dutch Research Council (NWO) through National Growth Fund grant NGF.1623.23.025, ``Qudits in theory and experiment''.
D.G.\ thanks the Isaac Newton Institute for Mathematical Sciences in Cambridge for its hospitality during the programme \emph{Mathematics of many-body entanglement}, where he presented preliminary results of this work.
The programme was supported by EPSRC grant EP/Z000580/1.

\paragraph*{Use of AI.}
All main ideas, proof strategies and initial versions of the proofs are due to the authors.
Generative AI tools played a significant role in helping us find the two-pass version of the algorithm for large $d$ (\cref{sec:compressed}).
We also used these tools to refine the proofs, clarify the exposition and improve the writing.

\renewcommand*{\bibfont}{\small\raggedright}
\setlength{\bibitemsep}{1.5pt}
\printbibliography

\appendix
\crefalias{section}{appendix}
\crefalias{subsection}{appendix}
\section{Properties of the two transforms}
\label{sec:properties}

We first prove unitarity of the induced transform and use its matrix entries to compute the Clebsch--Gordan coefficients of \cref{thm:cg}.
We then determine which shapes occur in \cref{thm:main} and how the partition algebra acts on their multiplicity spaces.
The same argument applied to successive prefixes of a word characterizes the basis of vacillating tableaux up to phases.

\subsection{Unitarity of the induced transform}
\label{sec:induced-unitary}

\begin{lemma}[{\cite[Lemma~3.3]{BruinsmaEtAlToolbox2026}}]
\label{lem:induced-unitary}
For every $m\ge1$ and $\alpha\vdash m-1$, the induced transform $\Uind{m}^\alpha$ of~\eqref{eq:uind-matrix} is a unitary from $V_\alpha\otimes\C^m$ onto $\bigoplus_\mu V_\mu$, where $\mu$ ranges over the diagrams of size $m$ with $\alpha\to\mu$.
\end{lemma}

\begin{proof}
Write $U=\Uind{m}^\alpha$.
Since $U$ intertwines two unitary representations by~\eqref{eq:U-intertwines}, $UU^\dagger$ commutes with $\bigoplus_\mu\Rrep_\mu(\pi)$ for every $\pi\in S_m$.
Each irrep in this sum occurs once, so Schur's lemma gives $UU^\dagger|_{V_\mu}=c_\mu\id_{V_\mu}$.
By~\eqref{eq:uind-matrix}, the projection of each column of $U$ onto $V_\mu$ has squared norm $d_\mu/(m\,d_\alpha)$.
Summing over the $m\,d_\alpha$ columns gives the trace of the block, so $c_\mu d_\mu=d_\mu$ for every $\mu$ and $UU^\dagger=\id$.
The branching rule gives $\sum_\mu d_\mu=m\,d_\alpha$, so $U$ is square and hence unitary.
\end{proof}

\subsection{Clebsch--Gordan coefficients}
\label{sec:cg-coefficients}

Fix diagrams $\lambda,\mu\vdash d$, tableaux $P\in\Path(\lambda)$ and $Q\in\Path(\mu)$, a label $\nu\in B_{\lambda\mu}$ and a letter $i\in[d]$.
In the expansion of $\Eop_\lambda\ket{P,i}$, the gate $\Split$ assigns the label $\nu$ precisely to the terms $\ket{T\to\lambda}\ket i$ with $T\in\Path(\nu)$.
Their amplitudes are $\bra{T\to\lambda}\Rrep_\lambda(t_i^{-1})\ket P=\bra P\Rrep_\lambda(t_i)\ket{T\to\lambda}$ since Young's matrices are real and orthogonal.
Applying the induced transform~\eqref{eq:uind-matrix} to these terms gives
\begin{equation}
  \bra{Q,\nu}\CGop^\lambda\ket{P,i}
  =\sqrt{\frac{d_\mu}{d\,d_\nu}}
  \sum_{T\in\Path(\nu)}
    \bra Q\Rrep_\mu(t_i)\ket{T\to\mu}\,
    \bra P\Rrep_\lambda(t_i)\ket{T\to\lambda}.
  \label{eq:cg-closed}
\end{equation}
The sum is the inner product of two real vectors indexed by the common prefix $T$.
Any other permutation sending $d$ to $i$ has the form $t_i g$ with $g\in S_{d-1}$.
By~\eqref{eq:prefix-action}, this change of representative multiplies both row vectors on the right by the same orthogonal matrix $\Rrep_\nu(g)$ and hence preserves their inner product.

Exchanging $(P,\lambda)$ and $(Q,\mu)$ also preserves the inner product.
Only the prefactor changes, giving the reciprocity relation
\begin{equation}
  \bra{P,\nu}\CGop^\mu\ket{Q,i}
    =\sqrt{\frac{d_\lambda}{d_\mu}}\;\bra{Q,\nu}\CGop^\lambda\ket{P,i}.
  \label{eq:reciprocity}
\end{equation}
This relation is the compatibility identity for queries in the Fourier basis~\cites[Appendix~E]{GrinkoYoshida2025}[Lemma~3.21]{FoxmanEtAl2026}.

\subsection{Shapes and the commutant}
\label{sec:commutant}

In~\eqref{eq:main-map} there is one copy of $V_\lambda$ for each vacillating tableau ending at $\lambda$.
We first determine when such a tableau exists.

\begin{lemma}[Shapes that occur]
\label{lem:shapes}
Let $\lambda\vdash d$.
The set $\Vac_{d,n}(\lambda)$ is nonempty exactly when $d-\lambda_1\le n$.
\end{lemma}

\begin{proof}
Starting from $(d)$, each removal followed by an addition increases the number of cells below the first row by at most one.
Thus $d-\lambda_1\le n$.
Conversely, let $k=d-\lambda_1\le n$, and fix a standard tableau of the diagram $(\lambda_2,\lambda_3,\ldots)$.
In each of the first $k$ steps, move the last cell of the first row to the position of the next entry of this tableau.
The first row has length greater than $\lambda_1$ before each removal and at least $\lambda_1$ afterwards, so it always accommodates the growing diagram below it.
Once we reach $\lambda$, we can remove and restore any removable cell for each of the remaining $n-k$ steps.
\end{proof}

To describe the operators on these multiplicity spaces, we pass from pairs of words to their equality patterns.
This proof of the commutant theorem will also identify the intermediate algebras in \cref{sec:path-basis}.

\begin{lemma}[{\cites[Theorem~3.6]{HalversonRam2005}[Theorem~6.1]{BenkartHalverson2019}}]
\label{lem:commutant}
The matrices $T_\sigma$, where $\sigma$ ranges over the diagrams of $P_n(d)$, span the commutant of $\rho_{d,n}$.
They are linearly independent, so that the action of $P_n(d)$ is faithful, exactly when $d\ge2n$.
\end{lemma}

\begin{proof}
A matrix commutes with $\rho_{d,n}$ exactly when its entries are constant on the orbits of pairs of words under simultaneous relabeling.
Each orbit is determined by its \emph{equality pattern}, the partition $\tau$ of the $2n$ positions in which two positions belong to the same block exactly when their letters agree.
Indeed, for two pairs with the same pattern, the bijection between the letters they use extends to a permutation of $[d]$.
The patterns that occur are those with at most $d$ blocks, so their orbit indicators $D_\tau$ form a basis of the commutant.

The matrix $T_\sigma$ requires equal letters within each block of $\sigma$ but allows different blocks to carry the same letter.
Hence $T_\sigma$ is the sum of $D_\tau$ over all patterns $\tau$ that coarsen $\sigma$.
On the diagrams with at most $d$ blocks, this change of basis is unitriangular in any order extending refinement.
The corresponding $T_\sigma$ therefore form a basis, and the full family is linearly independent exactly when every partition of $2n$ points has at most $d$ blocks, or equivalently $d\ge2n$.
\end{proof}

\subsection{The basis of vacillating tableaux}
\label{sec:path-basis}

Step $r$ of the cascade determines two diagrams, $\nu^{(r)}$ after removing a cell and $\lambda^{(r)}$ after adding one.
We can recover both labels from the chain of partition algebras of Halverson and Ram~\cite[Section~3]{HalversonRam2005}.
For $1\le r\le n$, let $\mathcal A_r$ be the image of $P_r(d)$ on the first $r$ letters, acting as the identity on the remaining letters.
Let $\mathcal A_{r-1/2}$ be the subalgebra spanned by the $T_\sigma$ for which $r$ and $r'$ lie in the same block of $\sigma$.
Extending a diagram by the block $\{r,r'\}$ tensors its matrix with the identity, so $\mathcal A_{1/2}\subseteq\mathcal A_1\subseteq\mathcal A_{3/2}\subseteq\cdots\subseteq\mathcal A_n$.

\begin{proposition}[Gelfand--Tsetlin property]
\label{prop:gt}
Fix a vacillating tableau $H\in\Vac_{d,n}(\lambda)$.
As $Q$ ranges over $\Path(\lambda)$, the vectors $(\Sch^{(d,n)})^\dagger\ket{Q,H}$ span a joint eigenspace of the centers of all the algebras in the chain.
The minimal central projectors of $\mathcal A_r$ distinguish the values of $\lambda^{(r)}$, and those of $\mathcal A_{r-1/2}$ distinguish the values of $\nu^{(r)}$.
Thus the centers determine the basis of each multiplicity space $\C^{\Vac_{d,n}(\lambda)}$ up to phases.
\end{proposition}

\begin{proof}
We suppress the identity on the last $n-r$ letters.
By \cref{lem:commutant}, $\mathcal A_r$ is the commutant of $\rho_{d,r}$, so its minimal central projectors select the isotypic components of $S_d$.
After step $r$ of the cascade they select the shape $\lambda^{(r)}$ of the current tableau.

At the intermediate level, the condition that $r$ and $r'$ lie in the same block is preserved under coarsening.
The same unitriangular change of basis as in \cref{lem:commutant} therefore identifies $\mathcal A_{r-1/2}$ with the operators in $\mathcal A_r$ that are block diagonal with respect to the last letter.
Write such an operator as $X=\sum_iX_i\otimes\proj i$ and set $\rho=\rho_{d,r-1}$, taking $\rho_{d,0}$ to be trivial.
Commutation with $\rho_{d,r}(\pi)$ amounts to $X_{\pi(i)}=\rho(\pi)X_i\rho(\pi)^\dagger$ for all $i$ and $\pi$.
In particular, $X_d$ commutes with $\rho(S_{d-1})$, and $X_i=\rho(t_i)X_d\rho(t_i)^\dagger$.
Conversely, any such $X_d$ defines an operator in $\mathcal A_{r-1/2}$ by this formula, since $\pi t_i=t_{\pi(i)}h$ with $h\in S_{d-1}$ by~\eqref{eq:ind-action}.

In the Schur basis of the first $r-1$ letters, the gate $E_r$ applies $\rho(t_i)^\dagger$ on the block labeled by $i$.
It therefore conjugates $X$ to $X_d\otimes\id$, identifying $\mathcal A_{r-1/2}$ with the commutant of $\rho(S_{d-1})$.
Its minimal central projectors select the isotypic components of $S_{d-1}$.
By~\eqref{eq:prefix-action}, these are indexed by the shape of the prefix $T$ in $T\to\lambda^{(r-1)}$, precisely the label $\nu^{(r)}$ exposed by $\Split$.

The induced transform preserves $\nu^{(r)}$, and the records~\eqref{eq:row-record} together with the final shape retain both labels in $H$.
Two different histories differ at some integer or half-integer level, so a central projector separates them.
In Schur coordinates the joint eigenspaces are therefore exactly $V_\lambda\otimes\Span\{\ket H\}$.
\end{proof}

\paragraph{Two letters.}
For $n=2$ and $d\ge2$, simultaneous relabeling has two orbits on words, the equal pairs and the unequal pairs.
Their uniform superpositions form an orthonormal basis of the invariant subspace,
\begin{equation}
  \ket{0_L}=\frac{1}{\sqrt d}\sum_{i}\ket{i,i},
  \qquad
  \ket{1_L}=\frac{1}{\sqrt{d(d-1)}}\sum_{i\ne j}\ket{i,j}.
  \label{eq:invariant-qubit}
\end{equation}
Every relabeling fixes the encoded qubit, and by \cref{thm:main} the partition algebra $P_2(d)$ acts on it as the full matrix algebra.

The cascade gives a second basis of the same qubit.
The two histories ending at $(d)$ have intermediate shapes $\lambda^{(1)}=(d)$ and $\lambda^{(1)}=(d-1,1)$.
For the first history both CG coefficients in~\eqref{eq:cg-cascade} equal $1/\sqrt d$ by~\eqref{eq:cg-closed}, giving the uniform state $d^{-1/2}\ket{0_L}+\sqrt{(d-1)/d}\,\ket{1_L}$.
The second history gives the orthogonal state $\sqrt{(d-1)/d}\,\ket{0_L}-d^{-1/2}\ket{1_L}$.
Its sign follows by considering the input $\ket{d,d}$, for which both CG steps have nonnegative coefficients by~\eqref{eq:cg-closed} since $t_d=e$.

\section{The full-path circuit}
\label{sec:full-path-app}

The full-path circuit stores a tableau $P$ by keeping a separate wire for each diagram $P_j$.
This makes the action of an adjacent transposition $s_j=(j,j+1)$ local.
It changes only $P_j$, and its coefficients are determined by $P_{j-1},P_j,P_{j+1}$.
Indeed, in Young's orthogonal basis we have~\cite[Section~2.4]{BruinsmaGrinkoOzols2026}
\begin{equation}
  \Rrep_\lambda(s_j)\ket P
    =\frac{1}{\Delta_j}\ket P+\sqrt{1-\frac{1}{\Delta_j^{2}}}\;\ket{P'},
    \qquad \Delta_j=\cont(P_{j+1}\setminus P_j)-\cont(P_j\setminus P_{j-1}).
  \label{eq:young}
\end{equation}
Here the content $\cont(\square)$ of a cell is its column index minus its row index, and $P'$ is obtained from $P$ by exchanging the entries $j$ and $j+1$.
If $P'$ is not standard, then $\Delta_j=\pm1$ and the second term vanishes.
Otherwise the two possible intermediate diagrams span a plane on which $s_j$ acts by a reflection, implemented by a rotation and a sign flip.

This already gives the gate $\Eop_\lambda$ of~\eqref{eq:E-def} as a sequence of controlled transpositions.
The induced transform~\eqref{eq:uind-matrix} must also absorb the letter $i$ into the output path.
We derive a recursion with one small orthogonal block per level (\cref{sec:induction}) and arrange the wires so that each block acts on neighboring diagrams (\cref{sec:full-path}).
We then prove the full-path bounds of \cref{tab:resources} (\cref{sec:cg-cost}).

\subsection{The induced transform level by level}
\label{sec:induction}

We call the diagrams of size $m$ \emph{level}~$m$.
The recursion starts with $\Uind{1}^{\varnothing}$, which maps the empty path and letter $1$ to the one-cell path.
At each subsequent level we use the local blocks of the embedding operation of Bruinsma, Grinko and Ozols~\cite[Definition~5.16 and Theorem~5.17]{BruinsmaGrinkoOzols2026}.
We derive their entries here since both the full-path circuit and the compressed circuit of \cref{sec:compressed} use them.

Fix $m\ge2$ and $\alpha\vdash m-1$.
We write an input basis vector of $\Uind{m}^\alpha$ as $\ket{T\to\alpha,i}$, where the prefix $T$ ends at some $\kappa\vdash m-2$, and an output basis vector as $\ket{S\to\mu}$, where the prefix $S$ ends at some $\beta\vdash m-1$.
Thus $\kappa\to\alpha$ and $\beta\to\mu$.
We need only consider $\mu$ with $\alpha\to\mu$, since the other summands are absent from~\eqref{eq:uind-matrix}.

Suppose first that $i=m$.
Then $t_m^{(m)}=e$, and~\eqref{eq:uind-matrix} keeps the input path and appends each diagram $\mu$ with $\alpha\to\mu$, with amplitude
\begin{equation}
 A_{m;\alpha,\alpha}[\mu,\star]=\sqrt{\frac{d_\mu}{m\,d_\alpha}} .
 \label{eq:star}
\end{equation}
The symbol $\star$ marks this case in what follows.

Now let $i<m$ and factor $t_i^{(m)}=t_i^{(m-1)}s_{m-1}$.
By~\eqref{eq:young}, $\Rrep_\mu(s_{m-1})$ changes only the diagram of size $m-1$, from $\alpha$ to some $\beta$ with $\kappa\to\beta\to\mu$.
By~\eqref{eq:prefix-action}, the remaining factor acts on the prefix $T\to\beta$ as $\Rrep_\beta(t_i^{(m-1)})$.
This is the action in the $V_\beta$ component of $\Uind{m-1}^\kappa\ket{T,i}$, whose prefactor in~\eqref{eq:uind-matrix} is $\sqrt{d_\beta/((m-1)d_\kappa)}$.
Taking the ratio of the prefactors at the two levels gives, for $i<m$ and $\kappa\to\beta$,
\begin{align}
 \bra{S\to\mu} \Uind{m}^\alpha\ket{T\to\alpha,i}
   &=A_{m;\alpha,\beta}[\mu,\kappa]\;\bra{S}\Uind{m-1}^\kappa\ket{T,i},
 \label{eq:factor}\\
 A_{m;\alpha,\beta}[\mu,\kappa]
   &=\sqrt{\frac{(m-1)\,d_\kappa d_\mu}{m\,d_\alpha d_\beta}}\;
     \bra{T\to\beta\to\mu}\Rrep_\mu(s_{m-1})\ket{T\to\alpha\to\mu}.
 \label{eq:A}
\end{align}
By~\eqref{eq:young}, the matrix entry in~\eqref{eq:A} depends only on the four diagrams $\kappa,\alpha,\beta,\mu$ and not on $T$.

Equations~\eqref{eq:star} and~\eqref{eq:factor} give a two-step implementation of $\Uind{m}^\alpha$.
For $i<m$ we first apply $\Uind{m-1}^\kappa$ to $\ket{T,i}$, retaining $\kappa$ alongside the resulting prefix $S$.
For $i=m$ we take $S=T\to\alpha$ and retain $\star$ instead.
In the second step we keep $S$ fixed and apply $A_{m;\alpha,\beta}$ to the retained label, obtaining the final diagram $\mu$.
The columns of this block are the common predecessors of $\alpha,\beta$, together with $\star$ if $\alpha=\beta$, and its rows are their common successors.
The first step is a direct sum of unitaries by \cref{lem:induced-unitary}.
Since the composition is also unitary, the second step is unitary on each summand indexed by $S$.
Thus every block is real orthogonal.

If $\alpha\ne\beta$, the only possible column is $\alpha\cap\beta$ and the only possible row is $\alpha\cup\beta$, so a nonempty block is a single entry.
This entry is $+1$ by orthogonality and positivity of the off-diagonal coefficient in~\eqref{eq:young}.
We call this change of path through a different diagram of size $m-1$ a \emph{detour}.

If $\alpha=\beta$, we call the block a \emph{return}.
Its columns are $\star$ and the diagrams $\kappa$ obtained by removing a cell of $\alpha$, its rows are the diagrams $\mu$ obtained by adding a cell to $\alpha$, and the diagonal coefficient in~\eqref{eq:young} gives
\begin{equation}
 A_{m;\alpha,\alpha}[\mu,\kappa]
  = \frac{1}{\cont(\mu\setminus\alpha)-\cont(\alpha\setminus\kappa)}
     \sqrt{\frac{(m-1)\,d_\kappa d_\mu}{m\,d_\alpha^2}} .
 \label{eq:return}
\end{equation}
For example, at $m=2$ we have $\alpha=\beta=(1)$.
In the row order $(2),(1,1)$, the columns $\star$ and $\varnothing$ are $(1,1)^{\mathsf T}/\sqrt2$ and $(1,-1)^{\mathsf T}/\sqrt2$, respectively.
The circuit must therefore distinguish a new letter at this level from the empty diagram carried up from level~$1$.

\subsection{The circuit}
\label{sec:full-path}

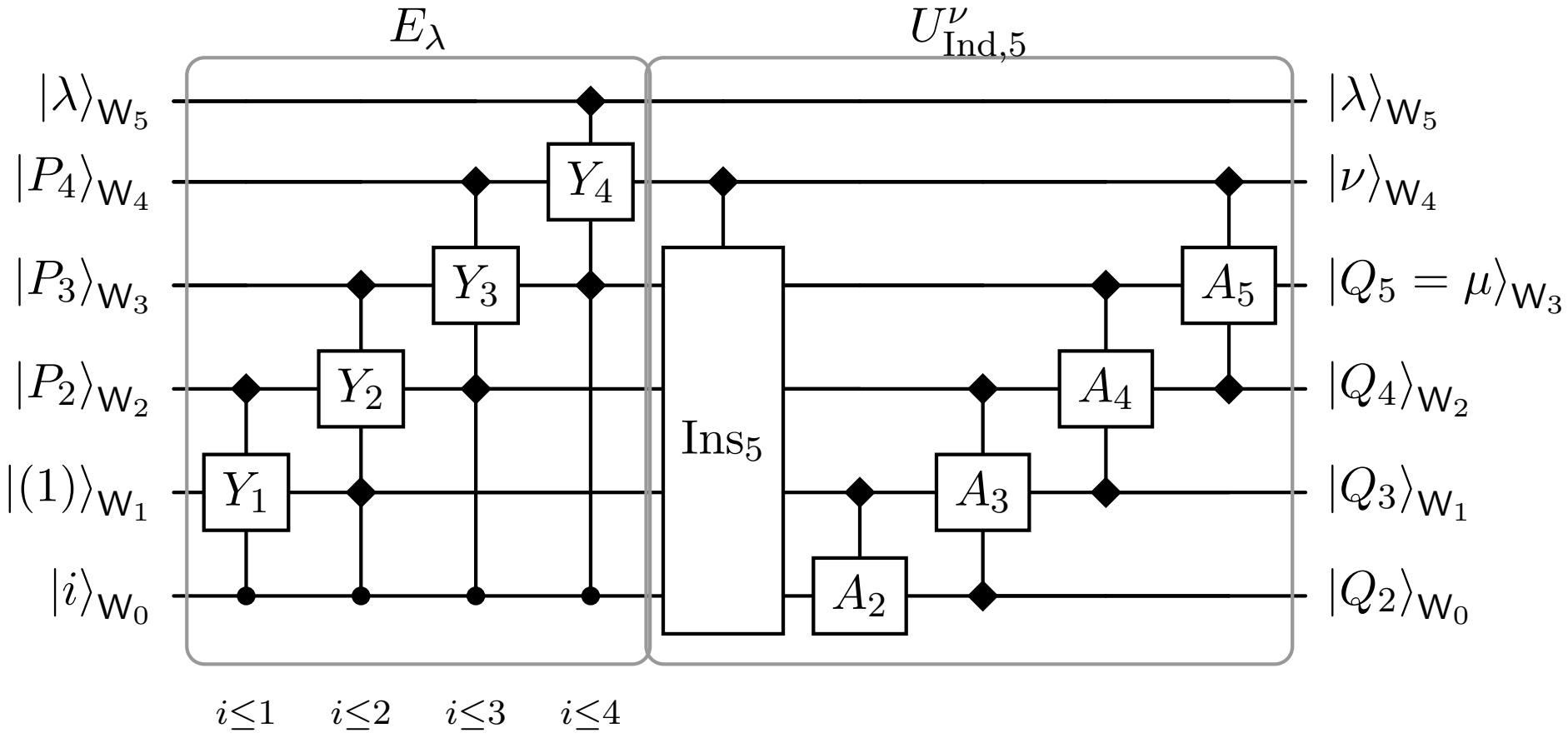
\begin{figure}[tbp]
\centering
\begin{quantikz}[row sep=0.22cm,column sep=0.24cm,wire types={q,q,q,q,q,q,n}]
 \lstick{$\ket{\lambda}_{\reg{W}_5}$}
 & \qw\gategroup[6,steps=4,style={draw=black!40,rounded corners,inner xsep=0pt,inner ysep=3pt},label style={label position=above,inner sep=2pt}]{$\Eop_\lambda$}
 & \qw & \qw & \valctrl{1} & \qw\gategroup[6,steps=5,style={draw=black!40,rounded corners,inner xsep=0pt,inner ysep=3pt},label style={label position=above,inner sep=2pt}]{$\Uind{5}^\nu$} & \qw & \qw & \qw & \qw & \rstick{$\ket{\lambda}_{\reg{W}_5}$}\\
 \lstick{$\ket{P_4}_{\reg{W}_4}$}
 & \qw & \qw & \valctrl{1} & \gate{Y_4}
 & \valctrl{1}
 & \qw & \qw & \qw & \valctrl{1} & \rstick{$\ket{\nu}_{\reg{W}_4}$}\\
 \lstick{$\ket{P_3}_{\reg{W}_3}$}
 & \qw & \valctrl{1} & \gate{Y_3} & \valctrl{-1}
 & \gate[4]{\Ins_5} & \qw & \qw & \valctrl{1} & \gate{A_5} & \rstick{$\ket{Q_5=\mu}_{\reg{W}_3}$}\\
 \lstick{$\ket{P_2}_{\reg{W}_2}$}
 & \valctrl{1} & \gate{Y_2} & \valctrl{-1} & \qw
 & & \qw & \valctrl{1} & \gate{A_4} & \valctrl{-1} & \rstick{$\ket{Q_4}_{\reg{W}_2}$}\\
 \lstick{$\ket{(1)}_{\reg{W}_1}$}
 & \gate{Y_1} & \valctrl{-1} & \qw & \qw
 & & \valctrl{1} & \gate{A_3} & \valctrl{-1} & \qw & \rstick{$\ket{Q_3}_{\reg{W}_1}$}\\
 \lstick{$\ket{i}_{\reg{W}_0}$}
 & \ctrl{-1} & \ctrl{-1} & \ctrl{-2} & \ctrl{-3}
 & & \gate{A_2} & \valctrl{-1} & \qw & \qw & \rstick{$\ket{Q_2}_{\reg{W}_0}$}\\
 & \push{\rule{0pt}{3ex}\scriptstyle i\leq 1} & \push{\rule{0pt}{3ex}\scriptstyle i\leq 2} & \push{\rule{0pt}{3ex}\scriptstyle i\leq 3} & \push{\rule{0pt}{3ex}\scriptstyle i\leq 4} & & & & & &
\end{quantikz}
\caption{The full-path circuit for $\CGop^\lambda$ with $d=5$, on the wires $\reg W_0,\ldots,\reg W_5$ of \cref{sec:full-path}.
The first group implements $\Eop_\lambda$ by controlled transpositions $Y_j$.
The second implements $\Uind{5}^\nu$ by the insertion~\eqref{eq:insertion} followed by the stages $A_m$.
A diamond selects a gate by the value on its wire, and a dot enables $Y_j$ if the letter satisfies the condition written below it.
The lower controls of $Y_1$ and $A_2$ are the constants $\varnothing$ and $(1)$, which are not drawn.}
\label{fig:cg-layer}
\end{figure}

We assume $d\ge2$, since for $d=1$ the transform is trivial.
As in \cref{fig:cg-layer}, the wires $\reg W_0,\ldots,\reg W_d$ initially hold $i,P_1,\ldots,P_d$, with $P_d=\lambda$.
Each wire has $O(d\log(d+1))$ qubits and can store a diagram as $d$ binary row lengths or the reserved symbol $\star$.
All controls, including $\lambda$, are read from the wires, so the circuit acts coherently on superpositions of shapes.

To implement $\Eop_\lambda$, we apply $Y_1,\ldots,Y_{d-1}$ in this order.
The gate $Y_j$ acts by~\eqref{eq:young} on $\reg W_j$ if $i\le j$, using the diagrams on the two neighboring wires as controls, with $P_0=\varnothing$ supplied as a constant for $j=1$.
The active gates thus implement $t_i^{-1}=s_{d-1}\cdots s_i$, with the empty product for $i=d$.
On each resulting path $T\to\lambda$, the last two wires hold $\nu=T_{d-1}$ and $\lambda$.
They serve as the register $\reg X$ in~\eqref{eq:split}, while the other wires together with $\nu$ specify $\ket{T,i}$.
Thus $\Split$ only relabels the wires.

To implement $\Uind{d}^\nu$, we first arrange the wires so that each stage $A_m$ of the recursion finds its two controls next to its target.
Since $t_i=s_i\cdots s_{d-1}$, every diagram of size less than $i$ remains unchanged.
We can therefore put $T_2,\ldots,T_{i-1}$ directly in their output positions and mark the first level still to be computed.
If $i=1$, the gate $\Ins_d$ replaces the letter on $\reg W_0$ by $\varnothing$.
If $i\ge2$, it writes on each wire $\reg W_j$ with $0\le j\le d-1$ the value
\begin{equation}
 w_j=\begin{cases}
        T_{j+2}, &0\leq j<i-2,\\
        \star, &j=i-2,\\
        T_j, &i-2<j\leq d-1 .
      \end{cases}
 \label{eq:insertion}
\end{equation}
For example, when $d=5$ and $i=4$, the wires after $\Ins_5$ hold $(T_2,T_3,\star,T_3,\nu,\lambda)$.
The two copies of $T_3$ on either side of the marker select the return at level~$4$.

In general, stage $A_m$ reads $\alpha$ from $\reg W_{m-1}$ and $\beta$ from $\reg W_{m-3}$, with $\beta=(1)$ for $m=2$.
It acts on $\reg W_{m-2}$ only when both controls are diagrams of size $m-1$.
On the column labels it applies $A_{m;\alpha,\beta}$, on the row labels it applies the transpose, and it fixes all other values.
These two sets of labels are disjoint, so the stage is an orthogonal involution.

We apply $A_2,\ldots,A_d$ in order and denote the output path by $Q$.
For $m<i$, the wire $\reg W_{m-1}$ holds $\star$ or a diagram of size $m+1$, so the stage is skipped.
For $m=i\ge2$, both controls hold $T_{i-1}$ and the target holds $\star$, so the stage writes $Q_i$ according to~\eqref{eq:star}.
For $m>i$, the controls hold $T_{m-1}$ and $Q_{m-1}$, and the target holds $T_{m-2}$, including $T_0=\varnothing$ when $m=2$ and $i=1$.
Thus the stage writes $Q_m$ with precisely the coefficient in~\eqref{eq:factor}.
After the last stage the wires $\reg W_0,\ldots,\reg W_{d-2}$ hold $Q_2,\ldots,Q_d$, and $\reg W_{d-1}$ and $\reg W_d$ still hold $\nu$ and $\lambda$.
The diagram $Q_1=(1)$ is fixed and is not stored.

\subsection{Gate count, depth and ancilla qubits}
\label{sec:cg-cost}

The gate $Y_j$ uses at most one controlled rotation and a sign flip, and a detour simply exchanges $\alpha\cap\beta$ with $\alpha\cup\beta$.
It remains to implement a return for a diagram $\alpha\vdash m-1$ supplied in superposition.
We first show how to compute its entries without computing the dimensions $d_\alpha$ and $d_\mu$.

Let $x_1<\cdots<x_h$ be the contents of the cells that can be added to $\alpha$ and $y_1<\cdots<y_{h-1}$ the contents of the cells that can be removed.
These contents interlace, $x_1<y_1<x_2<\cdots<y_{h-1}<x_h$.
Since $\alpha$ has $h-1$ distinct positive row lengths, $h(h-1)/2\le m-1$ and hence $h=O(\sqrt m)$.
Let $\mu_i$ be the diagram obtained by adding the cell of content $x_i$.
Its \emph{growth probability} is~\cite[Lemma~2.4]{BruinsmaGrinkoOzols2026}
\begin{equation}
  p_i=p(\alpha,\mu_i)=\frac{d_{\mu_i}}{m\,d_\alpha}=
  \prod_{\ell<i}\frac{x_i-y_\ell}{x_i-x_\ell}
  \prod_{i\le\ell<h}\frac{y_\ell-x_i}{x_{\ell+1}-x_i}.
  \label{eq:growth}
\end{equation}
The column $\star$ is $(\sqrt{p_i})_i$ by~\eqref{eq:star}.
For the predecessor $\kappa$ obtained by removing the cell of content $y_j$, formula~\eqref{eq:return} gives the column $v_j/\sqrt{p(\kappa,\alpha)}$, where $v_j=(\sqrt{p_i}/(x_i-y_j))_i$.
Orthogonality gives $\norm{v_j}=\sqrt{p(\kappa,\alpha)}$, so we can obtain the remaining columns by normalizing the $v_j$.
The products~\eqref{eq:growth} and the normalizations together take $O(h^2)$ arithmetic operations.

Interlacing puts every factor of~\eqref{eq:growth} in $[0,1]$.
We round within this interval, so the error of each product is bounded by the sum of the errors of its factors.
By the branching rule, $d_{\mu_i}\ge d_\alpha$ and $d_\alpha\ge d_\kappa$, giving $p_i\ge1/m$ and $\norm{v_j}\ge1/\sqrt{m-1}$.
Thus taking square roots and normalizing amplify rounding errors by at most a polynomial in $m$.

\paragraph{Synthesis of a return.}
Using the unchanged diagram $\alpha$, we reversibly encode each row or column label by a corner index and a tag distinguishing inputs from outputs, reserving one input index for $\star$.
We undo this encoding after the return.
Let $A$ be the matrix of the return and let $\ket{u_c}=\sum_i A[i,c]\ket{\mu_i}$ be its column $c$ in the output code.
The pairs $\ket c,\ket{u_c}$ span mutually orthogonal planes because $A$ is orthogonal and the two codes are disjoint.
Reflection in the hyperplane perpendicular to $(\ket c-\ket{u_c})/\sqrt2$ exchanges $\ket c$ and $\ket{u_c}$ and fixes the other pairs.
The product of these reflections therefore implements $A$ on the input code and $A^{\mathsf T}$ on the output code.

For each reflection, $h$ Givens rotations successively eliminate the $\ket{\mu_i}$ components of the normal vector, leaving $\ket c$.
We flip the sign of $\ket c$ and undo the rotations.
After $j$ rotations the pivot is $\sqrt{(1+\sum_{i\le j}A[i,c]^2)/2}\ge1/\sqrt2$, so all rotation angles are well conditioned.
For each Givens rotation we recode the two basis states to differ in one bit and rotate that bit conditional on the common bits.
We compute the angle from the partial sums in a binary register and apply one controlled rotation per angle bit.
For a contribution $\theta$ to the angle, two CNOTs interleaved with a half-angle circuit $W$ and its inverse give the identity when disabled and $WXW^\dagger X$ when enabled, where $X$ is the bit flip.
Since $X$ reverses the angle of a real plane rotation, the latter product gives the desired rotation and cancels any global phase of $W$.
We then undo the angle computation and the recoding.

\paragraph{Resources.}
Each return uses $2h^2=O(m)$ rotations and $h$ sign flips.
For the error estimate it suffices to use the looser bound of $2d^2$ rotations per stage.
The bounds on probabilities, norms and pivots allow us to implement each rotation with error $\eps/(4d^3)$ using $O(\log(d/\eps))$ bits of precision, including guard bits.
The error of a controlled stage is the maximum over its control values, so the errors of the $2(d-1)$ stages $Y_j$ and $A_m$ sum to at most $\eps$.

To find all corners, we compare consecutive row lengths and collect the marked positions with a reversible sorting network.
We pad the corner lists to a common length $O(\sqrt d)$ and run the same $O(d)$ arithmetic operations on every branch, disabling rotations at unused indices.
Since the control diagrams remain unchanged, we can uncompute the entries and angles after applying the block.
Each stage thus uses $\softO(d)$ gates and ancilla qubits.

For the insertion~\eqref{eq:insertion}, we move $i$ into a temporary register, leaving $\reg W_0$ blank.
If $i\ge3$, we clear the fixed diagram $(1)$ on $\reg W_1$ and swap $\reg W_j$ with the blank $\reg W_{j-2}$ for $j=2,\ldots,i-2$ in increasing order.
We then copy $T_{i-1}$ into the blank $\reg W_{i-3}$ by bitwise CNOTs, retaining the original on $\reg W_{i-1}$, and write $\star$ on the remaining blank $\reg W_{i-2}$.
For $i=2$ we write the marker directly on $\reg W_0$, and for $i=1$ we write $\varnothing$ there.
The marker position, or its absence for $i=1$, lets us erase the temporary letter by a scan of the wires.
Controlling the swaps and CNOTs by comparisons with $i$ costs $\softO(d^2)$ gates and $\softO(d)$ ancilla qubits.
In total the path occupies $\softO(d^2)$ qubits, and the circuit uses $\softO(d^2)$ gates and depth and $\softO(d)$ ancilla qubits, which proves part~(a) of \cref{thm:cg}.

In the cascade of \cref{sec:cascade}, the gate $\Rec$ converts the pair $(\lambda,\nu)$ on the wires $\reg W_d$ and $\reg W_{d-1}$ into a record by scanning the row lengths of $\lambda$, $\nu$ and $Q_d$.
To restore the input layout for the next letter, we relabel the wires $\reg W_0,\ldots,\reg W_{d-2}$ as $\reg W_2,\ldots,\reg W_d$ and restore the wire $\reg W_1$, which holds the fixed diagram $(1)$.
Each ideal step restores the ancillas and unused padding to $\ket0$.
With error $\eps/n$ per step we can therefore reuse the workspace throughout the cascade, giving the full-path bounds of \cref{tab:resources}.

\section{Beals induction with oblivious amplitude amplification}
\label{sec:coordinates}

The full-path circuit of \cref{sec:full-path-app} stores a diagram for each prefix of the tableau.
In this appendix we store just the coordinates of the entries.
An adjacent transposition then reads only two cells, so a cycle costs $\softO(d)$ gates.
The difficulty is that Beals's induction step produces the desired tableau together with a copy of the input letter~\cites{Beals1997}[Section~4]{BruinsmaGrinkoOzols2026}.
Erasing the letter one value at a time would bring the cost back to $\softO(d^2)$.
Following Rajakumar, Rathore and Zhou~\cite[Theorem~4.2]{RajakumarRathoreZhou2026}, we erase it in $O(\sqrt d)$ calls to the induction step and its inverse.
This gives the $\softO(d^{3/2})$ bound in \cref{thm:cg}(b).

\paragraph{From a tableau to a prefix.}
We store the row and column of each entry of $P\in\Path(\lambda)$ and the row lengths of $\lambda$, using $\softO(d)$ qubits.
To implement $\Eop_\lambda$, we apply $Y_1,\ldots,Y_{d-1}$ in this order, as in \cref{sec:full-path}.
For $i\le j$, the gate $Y_j$ acts by the transposition $s_j$ of~\eqref{eq:young}.
We reversibly sort the two cells containing $j$ and $j+1$, keeping one bit for their order.
The matrix in~\eqref{eq:young} acts on this bit, after which we undo the sorting.
If the two entries cannot be exchanged, only the sign in~\eqref{eq:young} is needed.

After $\Eop_\lambda$ the tableau has the form $T\to\lambda$.
Suppose that $d$ occupies the last cell of row $a$.
The gate $\Split$ moves $a$ into a record register, erases the column index using $\lambda_a$ and decrements $\lambda_a$.
This leaves the prefix $T$ of shape $\nu$ with a blank last cell.
We retain a copy of $\nu$ throughout induction and encode the letter $i$ as a digit in $\{0,1,\ldots,d\}$, reserving $0$ for the output.

\paragraph{Producing the tableau.}
Starting from $T\in\Path(\nu)$, the forward circuit adds the entry $d$ in superposition over all addable cells of $\nu$.
By~\eqref{eq:star} the resulting state is $\sum_{\mu:\nu\to\mu}\sqrt{d_\mu/(d\,d_\nu)}\,\ket{T\to\mu}$, with the stored shape updated to $\mu$.
We then apply $\Rrep_\mu(t_i)$, controlled by the digit, using the adjacent transpositions in reverse order to those in $\Eop_\lambda$.
By~\eqref{eq:uind-matrix} the registers now hold $\ket i\otimes\Uind{d}^\nu\ket{T,i}$.
Different letters can contribute to the same output tableau, so we cannot recover $i$ from the tableau to erase the digit.

\paragraph{Erasing the digit.}
We choose the amplitude of the digit $0$ so that an integer number of amplification rounds suffices for every input.
Set $k=\lceil\sqrt d\,\rceil$ and $\theta=\pi/(4k+2)$, and choose a unitary $M$ on the digit register with
\begin{equation}
  M^\dagger\ket0=\sqrt{1-d\sin^2\theta}\;\ket0+\sin\theta\sum_{i=1}^d\ket i .
  \label{eq:mix}
\end{equation}
The right-hand side is a unit vector since $d\sin^2\theta\le d\,\theta^2<\pi^2/16$.
Write $A$ for the forward circuit followed by $M$, and let $\Pi_0$ and $\Pi_{\rm in}$ project onto digit $0$ and onto the valid initial states of the forward circuit, respectively.
On the input subspace let $V$ denote the isometry $\ket{T,i}\mapsto\ket0\otimes\Uind{d}^\nu\ket{T,i}$, suppressing the unchanged copy of $\nu$.
For every $v$ in that subspace,
\begin{equation}
  \Pi_0 A v=\sin\theta\,Vv,\qquad
  \Pi_{\rm in}A^\dagger \Pi_0 A v=\sin^2\theta\,v .
  \label{eq:induction-success}
\end{equation}
The first identity holds because $\bra0M\ket i=\sin\theta$ for every letter.
Taking the adjoint of the restricted map $\Pi_0 A|_{\operatorname{im}\Pi_{\rm in}}=\sin\theta\,V$ and composing it with the map itself gives the second identity, since $V^\dagger V=\id$.

For a unit input $v$, the vector $Av$ thus makes angle $\theta$ with the component orthogonal to the target subspace.
The product of reflections $-A(\id-2\Pi_{\rm in})A^\dagger(\id-2\Pi_0)$ rotates $Av$ towards $Vv$ by $2\theta$ in their common plane~\cite[Lemma~4.1 and Theorem~4.2]{RajakumarRathoreZhou2026}.
Neither reflection depends on $v$.
After $k$ rounds the angle is $(2k+1)\theta=\pi/2$, so the ideal circuit outputs $Vv$ exactly.

For a single CG transform, we use the retained control $\lambda$ and the label $\nu$ to erase $a$.
In the cascade we keep $a$ and compare the output shape $\mu$ with $\nu$ to find the row $b$ of the added cell.
Removing that cell from $\mu$ recovers $\nu$, so we can erase its copy and retain only the record $(a,b)$ of~\eqref{eq:row-record}.

\paragraph{Cost and precision.}
Each controlled cycle uses $O(d)$ adjacent transpositions.
To prepare~\eqref{eq:mix}, we rotate $\ket0$ against each of the $d$ letters in turn, transferring amplitude $\sin\theta$ to each letter.
The squared amplitude remaining at $\ket0$ is always at least $1-\pi^2/16$.
To add the last cell, we compute the growth probabilities~\eqref{eq:growth} of the addable cells of $\nu$ and prepare their square roots from the blank code by a single reflection, as in \cref{sec:cg-cost}.

The reflection for $\Pi_0$ tests a single digit.
For $\Pi_{\rm in}$ we check that the digit is a letter, the last cell is blank, the stored shape agrees with the copy of $\nu$ and the work registers are initialized.
We also check that the first $d-1$ entries form a standard tableau of shape $\nu$.
Sorting the cells by row and then by column within each row lets us check that row $r$ has exactly the columns $1,\ldots,\nu_r$ in order of increasing entry.
Sorting by column and then by row lets us check the column inequalities.
We undo both sorts using separate workspace.
The two tests and the shape updates cost $\softO(d)$ gates.

The amplification uses $2k+1$ calls to $A$ or $A^\dagger$ in all.
Including $\Eop_\lambda$, there are $O(d^{3/2})$ rotations.
We use a fixed default angle for invalid control values and $O(\log(2d/\eps))$ bits of precision, including guard bits, to approximate each rotation within $\eps/(Cd^{3/2})$ for a sufficiently large constant $C$.
The total error is at most $\eps$ by the composition bound in \cref{sec:notation}.
Each call uses $\softO(d)$ gates and reuses the same $\softO(d)$ ancilla qubits.
This gives gate count and depth $\softO(d^{3/2})$ for the CG transform and $\softO(nd^{3/2})$ for its cascade with error $\eps/n$ per letter.

\section{A circuit for large alphabets}
\label{sec:compressed}

For a word of length $n$, at most $n$ entries of the output tableau lie below the first row (\cref{lem:shapes}).
When $d$ is large, storing just these entries saves space, but the circuits of \cref{sec:full-path-app,sec:coordinates} still traverse up to $d$ levels for each letter.
Two observations let us avoid this dependence on $d$.
First we move the controlled permutations $\Eop_\lambda$ to the beginning of the cascade, where they simply relabel the letters (\cref{sec:two-passes}).
Then we group consecutive levels of the induced transform into intervals and implement each interval by a tree of rotations (\cref{sec:compressed-routing,sec:compressed-interval}).
This gives the last row of \cref{tab:resources} and, as a consequence, a CG transform for diagrams with few cells below the first row (\cref{sec:compressed-cg}).
We assume $d\ge2$, since for $d=1$ all labels are fixed.

\paragraph{The first letter.}
Consider the first step of the cascade with input letter $i=1$.
The initial tableau has shape $(d)$, so $\Eop_{(d)}$ is the identity and $\Split$ leaves the one-row tableau $P$ of shape $\nu=(d-1)$.
In the recursion of \cref{sec:induction}, the stages at the levels $m=2,\ldots,d$ are returns as long as the output path has a single row.
By~\eqref{eq:return}, the return at level $m$ receives the amplitude $1/\sqrt{m-1}$ on the one-row path, leaves $1/\sqrt m$ on it, and puts $-1/\sqrt{m(m-1)}$ on the path that places the entry $m$ in the second row, for which all later stages are detours.
Hence
\begin{equation}
  \Uind{d}^{(d-1)}\ket{P,1}=\frac{1}{\sqrt d}\,\ket{P\to(d)}-\sum_{m=2}^{d}\frac{1}{\sqrt{m(m-1)}}\;\ket{Q_{(m,2)}},
  \label{eq:first-letter}
\end{equation}
where $Q_{(m,2)}$ is the tableau of shape $(d-1,1)$ whose second row contains the entry $m$.
Each of the $d-1$ rotations couples the one-row path to a different tableau $Q_{(m,2)}$.
Only the amplitude on the one-row path passes from one rotation to the next.
We will exploit this same property whenever the rows below the first row stay fixed over a range of levels.

\subsection{Compressed tableaux}
\label{sec:compressed-tableaux}

We call the rows of a diagram below its first row its \emph{tail}, and the cells in these rows \emph{tail cells}.
By \cref{lem:shapes}, a tableau that occurs after $s$ letters has at most $s$ tail cells.
We write a tail cell of a tableau as a pair $(e,r)$ of its entry $e$ and its row $r$.
A \emph{compressed tableau} is the list of the tail cells of a tableau, sorted by increasing entry.
It determines the tableau: the entries that do not appear in the list fill the first row in increasing order, and the entries of each tail row fill it from left to right.
Likewise, counting the tail cells with entries at most $m$ in each row gives the tail of the diagram $P_m$ on the path, and the length of its first row follows by subtraction from $m$.
The register $\reg T$ consists of $n$ slots of $O(\log(d+1))$ qubits each, of which the unused ones are blank.
It starts with the empty list, which encodes the tableau $Q^{(0)}$ of shape $(d)$.
Whenever a circuit stores a diagram, it stores only its tail, which has at most $n$ cells.

\subsection{Two passes over the word}
\label{sec:two-passes}

\begin{figure}[htbp]
\centering
\input{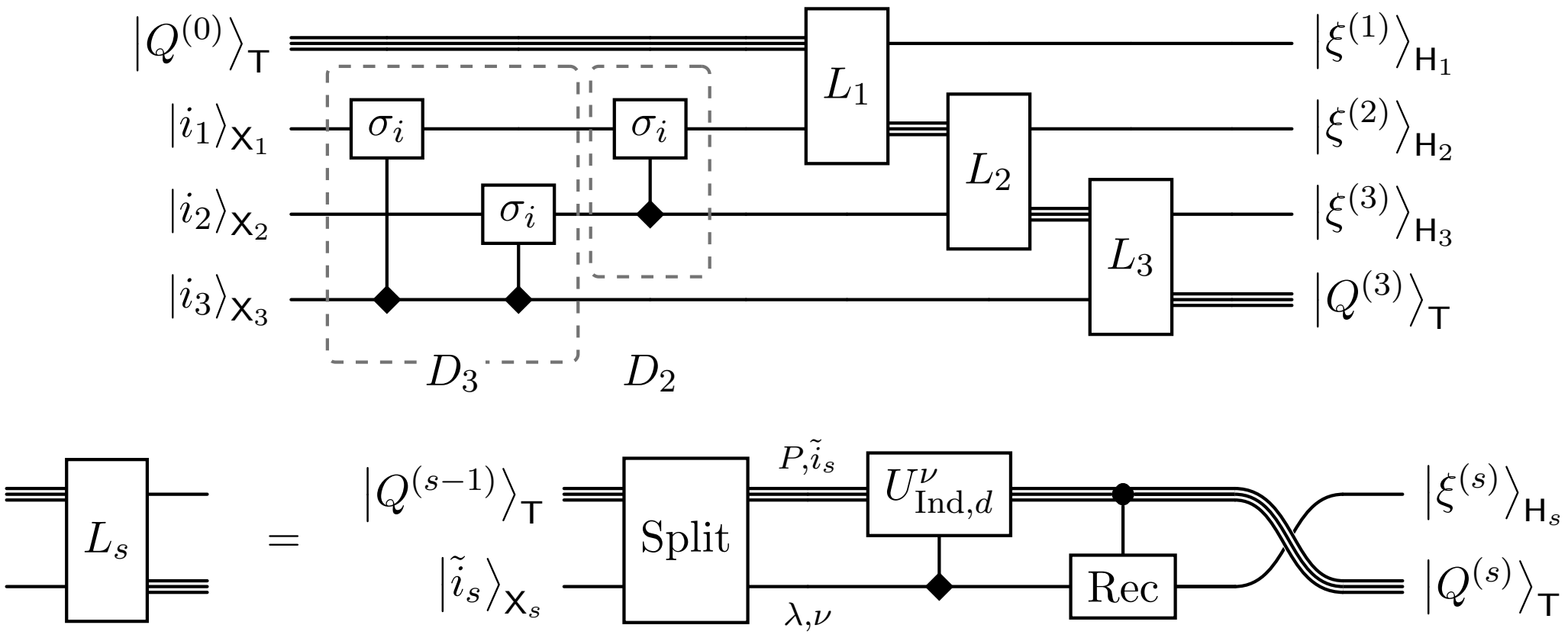}
\caption{Top: the two passes~\eqref{eq:two-passes} for $n=3$.
The gates $D_3$ and $D_2$ of the first pass relabel the earlier letters by $\sigma_i$, where $i$ is the letter on the wire with the diamond, and leave the relabeled letter $\tilde i_s$ in $\reg X_s$.
Bottom: the gate $L_s$ of the second pass, which is the circuit of \cref{fig:l-step} without the controlled permutation.
For $Q^{(s-1)}=P\to\lambda$ with $P\in\Path(\nu)$, the gate $\Split$ puts $(P,\tilde i_s)$ on the triple line and $(\lambda,\nu)$ on the lower wire.
The induced transform, selected by $\nu$, consists of the $n$ stages of \cref{fig:compressed-stage}, and $\Rec$, controlled by the output tableau $Q^{(s)}$, writes the record $\xi^{(s)}$.}
\label{fig:compressed-passes}
\end{figure}

Write step $s$ of the cascade~\eqref{eq:cg-cascade} as $\CGop_s=L_sE_s$, where $L_s$ consists of the gates of \cref{fig:l-step} that follow the controlled permutation $E_s$.
The gate $E_s$ applies $\Rrep_\lambda(\sigma_i)$ to the tableau, where $i$ is the letter in position $s$ and $\sigma_i=t_i^{-1}$.
As a relabeling of the alphabet, $\sigma_i$ sends $i$ to $d$, decreases every letter $x>i$ by one and fixes every letter $x<i$.
Let $D_s$ be the gate that applies $\sigma_i$ to each of the letters in positions $1,\ldots,s-1$, controlled by the letter $i$ in position $s$.
By \cref{thm:main}, the transform $\Sch^{(d,s-1)}$ maps the relabeling of the first $s-1$ letters by $\sigma_i$ to the action of $\sigma_i$ on the tableau, so
\begin{equation}
 E_s\bigl(\Sch^{(d,s-1)}\otimes\id\bigr)=\bigl(\Sch^{(d,s-1)}\otimes\id\bigr)D_s .
 \label{eq:move-cycle}
\end{equation}
We use this identity to move $E_n$ to the right of $\Sch^{(d,n-1)}=\CGop_{n-1}\cdots\CGop_1$, then $E_{n-1}$ to the right of $\Sch^{(d,n-2)}$, and so on.
The gate $E_1$ is the identity, because it acts on the trivial representation.
We obtain
\begin{equation}
 \Sch^{(d,n)}
   =\underbrace{(L_n E_n)\cdots(L_1 E_1)}_{\text{cascade}}
   =\underbrace{L_n\cdots L_1}_{\text{second pass}}\;\underbrace{D_2\cdots D_n}_{\text{first pass}} .
 \label{eq:two-passes}
\end{equation}
The circuit therefore makes two passes over the word (\cref{fig:compressed-passes}).
The first pass applies $D_n,\ldots,D_2$ in this order.
It runs from the last letter to the first, and each gate $D_s$ is controlled by a letter that the gates $D_{s+1},\ldots,D_n$ have already relabeled.
We write $\tilde i_s$ for the letter in position $s$ after the first pass.
For example, for $d=5$ the first pass maps the word $(5,4,2)$ to $(4,3,2)$ by $D_3$ and then to $(3,3,2)$ by $D_2$, which is controlled by the relabeled second letter $3$.
The second pass applies $L_1,\ldots,L_n$ to the relabeled letters, from the first letter to the last.

The first pass consists of $\binom n2$ controlled relabelings of a single letter, each implemented by a comparison and reversible arithmetic.
In the gate $L_s$, the relabelings $\Split$ and $\Rec$ act on compressed tableaux.
The gate $\Split$ removes the record with entry $d$ if present and stores its row $a$.
If the record is absent, it sets $a=1$ and leaves the list unchanged.
We keep the tail of the resulting shape $\nu$ throughout induction.
Comparing it with the tail of the output shape $\mu$ gives the row $b$ of the added cell, with $b=1$ if the tails agree.
The gate $\Rec$ retains $(a,b)$ and erases the stored tail of $\nu$ using $\mu$ and $b$.
It remains to implement the induced transform $\Uind{d}^\nu$, selected by $\nu$, on a compressed tableau with at most $n-1$ tail cells.

\subsection{The induced transform on compressed tableaux}
\label{sec:compressed-routing}

Let $P\in\Path(\nu)$ be the input tableau and $Q$ an output tableau.
We follow the recursion of \cref{sec:induction} and group its levels.
The stage at level $m$ compares the diagrams $P_{m-1}$ and $Q_{m-1}$.
They have the same size, so they are equal exactly when their tails are equal.
If they differ, the stage is a detour, which has amplitude $+1$ and forces $Q_m=P_{m-1}\cup Q_{m-1}$.
If they are equal, the stage is a return, which applies the matrix given by~\eqref{eq:star} and~\eqref{eq:return}.

\paragraph{The continuing coordinate and sites.}
Consider returns at two consecutive levels $m$ and $m+1$.
A row of the return at level $m$ adds a cell to the diagram $P_{m-1}$, and a column of the return at level $m+1$ removes a cell from $P_m$.
If the entry $m$ lies in the first row of both the input and the output tableau, then the cell that is added to the first row at level $m$ is the cell that is removed from the first row at level $m+1$.
We identify these two coordinates and call the result the \emph{continuing coordinate}, denoted $\circ$.
Every other coordinate belongs to a single level, and we call it a \emph{site}.
An input site of level $m$ is either $(m,\star)$, for the column $\star$, or $(m,r)$, for the column that removes the last cell of the tail row $r$.
An output site $(m,h)$ stands for the row that adds a cell to the tail row $h$, which creates the tail cell $(m,h)$ of the output tableau.
In these terms, a run of consecutive returns passes amplitude along the continuing coordinate, receives amplitude at input sites and releases amplitude at output sites.
In the example~\eqref{eq:first-letter}, the continuing coordinate carries the amplitude of the one-row path and the output sites are $(m,2)$.

\paragraph{Registers.}
The compressed induced transform acts on two lists of tail cells and on a \emph{channel register} $\reg C$, which holds either $\circ$ or a site.
The list $\reg B$ holds the tail cells of the output tableau that are already determined, and the list $\reg S$ holds the tail cells of the input tableau that have not been read yet.
We initialize the three registers by moving the letter into the channel,
\begin{equation}
  (P,i)\longleftrightarrow
  \bigl(B=P_{<i},\ S=P_{\ge i},\ C=(i,\star)\bigr),
  \label{eq:initialize-lists}
\end{equation}
where $P_{<i}$ and $P_{\ge i}$ consist of the tail cells of $P$ with entries less than $i$ and at least $i$, respectively.
This initialization follows~\eqref{eq:uind-matrix}: the cycle $t_i$ does not change the diagrams of size less than $i$, so the tail cells of $P$ with entries below $i$ belong to the output as well, and the recursion starts in the column $\star$ at level $i$.
No separate copy of the letter remains, because the site $(i,\star)$ contains it.

Let $\eta(B)$ and $\eta(S)$ be the vectors that count the tail cells of the two lists in each tail row, and let $\tau$ be the tail of $\nu$.
Between two stages, the lists determine whether the recursion is in a return or in a detour:
\begin{equation}
 \Delta=\eta(B)+\eta(S)-\tau
   =\begin{cases}
       0 & \text{in a return},\\
       \mathbf e_h & \text{in a detour with an extra output cell in the tail row }h ,
     \end{cases}
 \label{eq:tail-counts}
\end{equation}
where $\mathbf e_h$ is the unit vector of row $h$.
During a detour no amplitude is in transit, and the channel holds $\circ$ as a blank value.

\begin{figure}[htbp]
\centering
\input{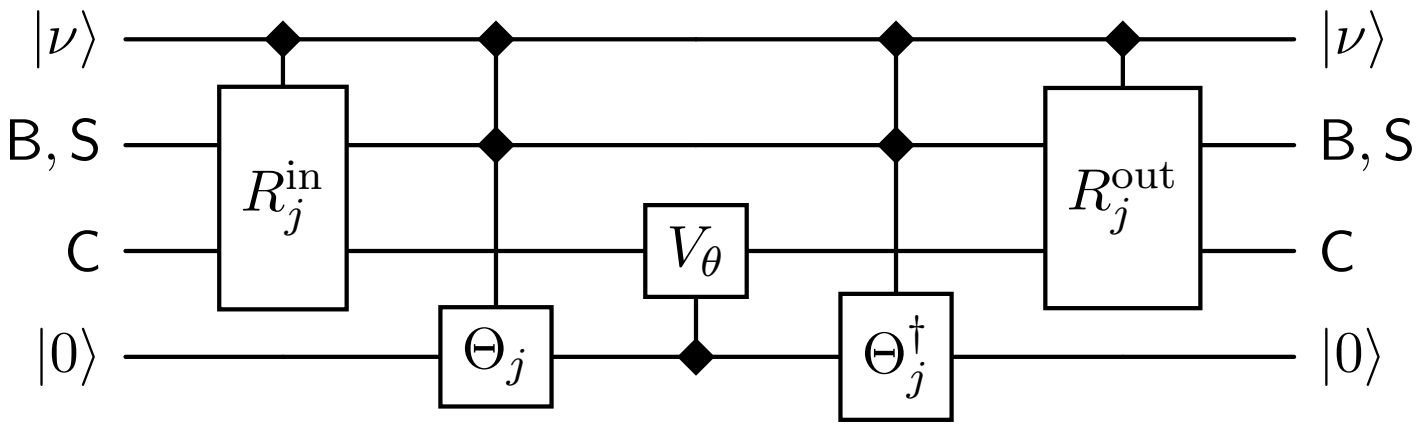}
\caption{Stage $j$ of the compressed induced transform, for $j=0,\ldots,n-1$.
The routing gates $R_j^{\rm in}$ and $R_j^{\rm out}$ update the lists $\reg B$, $\reg S$ and the channel $\reg C$ by the rules~\eqref{eq:routes}.
Between them, $\Theta_j$ computes the descriptor $\theta$ of~\eqref{eq:range} from the lists and $\nu$, the interval gate $V_\theta$ of \cref{fig:compressed-interval} acts on the channel, and $\Theta_j^\dagger$ erases the descriptor, whose controls $V_\theta$ does not change.}
\label{fig:compressed-stage}
\end{figure}

We index the stages by the number of output tail cells already written.
Stage $j$ acts on branches with $\abs B=j$ and either appends one cell to $B$ or completes the output.
It consists of two classical routing gates $R_j^{\rm in}$ and $R_j^{\rm out}$ with an interval gate $V_\theta$ between them (\cref{fig:compressed-stage}).
The routing gates handle detours, while $V_\theta$ performs a whole run of returns.
We will see that $n$ stages, numbered $0,\ldots,n-1$, suffice.

\paragraph{The interval gate.}
After $R_j^{\rm in}$ we test $\abs B=j$ and $\Delta=0$ on the updated lists.
When both tests pass, the diagrams in the run have the same tail $\eta=\eta(B)$ until amplitude leaves at an output site or the input reaches its next tail cell.
The gate $\Theta_j$ computes the descriptor of this run,
\begin{equation}
 \theta=(\eta(B),\ell,b),\qquad
 \ell=1+\operatorname{last}(B),\qquad b=\operatorname{first}(S),
 \label{eq:range}
\end{equation}
where $\operatorname{last}(B)$ is the entry of the last tail cell of $B$ and $\operatorname{first}(S)$ is the entry of the first tail cell of $S$, with the default values $0$ for an empty $B$ and $d$ for an empty $S$.
On all other branches $\Theta_j$ leaves a blank descriptor, for which the interval gate is the identity.
The interval gate $V_\theta$ applies the returns of the levels $m=\ell,\ldots,b$ in increasing order.
These are the matrices
\begin{equation}
  A_m=A_{m;\alpha_m,\alpha_m},\qquad
  \alpha_m=(m-1-j,\eta),
  \label{eq:interval-returns}
\end{equation}
where $(m-1-j,\eta)$ denotes the diagram with $m-1-j$ cells in the first row and tail $\eta$.
The matrix $A_m$ acts on $\circ$ and on the sites of level $m$, and we set $A_1=[1]$, which maps the site $(1,\star)$ to $\circ$.
The run includes the level $b$, because the return $A_b$ compares the diagrams $P_{b-1}$ and $Q_{b-1}$, which do not yet contain the tail cell with entry $b$.
If two tail cells of the input have consecutive entries, it can happen that $\ell=b+1$, in which case $V_\theta$ is the identity; we also allow $\ell=d+1$.

Amplitude can enter the run at any of its levels: at the level $i$ of the initial site $(i,\star)$, at the level of an input site created by the routing gate, or at the level $\ell$ on the continuing coordinate.
An input site of level $m$ is not affected by the matrices of the earlier levels, and an output site of level $m$ is not affected by those of the later levels.
The product $A_b\cdots A_\ell$ therefore implements the entire run, even if the level at which the run is entered is in superposition.

\Needspace{10\baselineskip}
\paragraph{The routing gates.}
For a nonempty list we write $S=(e,r)\,S'$, where $(e,r)$ is its first tail cell, and we write $B\cdot x$ for the list $B$ with $x$ appended.
Each routing gate tests $\abs B=j$ on its own input.
When this holds it uses the corresponding rules below, where $h$ denotes a tail row.
Each gate leaves the other configurations that reach it unchanged.
\begin{equation}
\setlength{\arraycolsep}{6pt}
\begin{array}{@{}llccc@{}}
 \toprule
 \text{Gate}&\text{Condition}& B_{\rm new}&S_{\rm new}& C_{\rm new}\\
 \midrule
 R_j^{\rm in} & C=\circ,\ \Delta=\mathbf e_h,\ S\ne\varnothing,\ r=h
     & B & S' & (e+1,r)\\
              & C=\circ,\ \Delta=\mathbf e_h,\ S\ne\varnothing,\ r\ne h
     & B\cdot(e+1,r) & S' & \circ\\
 \midrule
 R_j^{\rm out}& \Delta=0,\ C=(m,h)
     & B\cdot(m,h) & S & \circ\\
              & \Delta=0,\ C=\circ,\ S\ne\varnothing
     & B\cdot(e+1,r) & S' & \circ\\
 \bottomrule
\end{array}
\label{eq:routes}
\end{equation}
These rules translate the recursion~\eqref{eq:factor} to compressed tableaux.
Suppose first that the interval gate ends at an output site $(m,h)$.
The output tableau then has the tail cell $(m,h)$, which the third rule appends to $B$.
A detour begins, in which the output has one extra cell in row $h$.
As long as the input adds cells to the first row, the detour forces the output to do the same.
When the input reaches its next tail cell $(e,r)$, there are two cases, which the gate $R^{\rm in}$ of the next stage distinguishes.
If $r=h$, the input fills the extra cell, so the two paths agree at level $e$, and a return begins at level $e+1$ in the column that removes this cell.
The first rule therefore moves the tail cell from $S$ to the input site $(e+1,r)$, which is valid because the last cell added to $P_e$ is removable.
If $r\ne h$, the union of the two diagrams forces the output to add a cell to row $r$ one level later.
The second rule appends the resulting tail cell $(e+1,r)$ to $B$, and the detour continues.

Suppose now that the interval gate ends on $\circ$ and that $S$ is not empty.
At the level $b=e$ the input adds a cell to the tail row $r$, whereas the output has added a cell to the first row.
The union of the two diagrams again forces the tail cell $(e+1,r)$ of the output.
This is the fourth rule.
The output prefix now consists of $P_e$ with one extra cell in its first row, so the next run starts on $\circ$ with a removable first-row cell.
The output is complete if the interval ends on $\circ$ with $S$ empty, or if $S$ is empty during a detour with $\Delta=\mathbf e_h$.
A match that consumes the last cell of $S$ still starts a return at level $e+1$.

In particular, $B$ always records the tail of a valid output prefix through its last recorded entry.
This holds initially by truncation of $P$.
An output site adds an addable cell, a forced step takes the union of two Young diagrams, and a match leaves $B$ unchanged.
Thus $\alpha_\ell$ in~\eqref{eq:interval-returns} is a Young diagram whenever an interval starts, and the subsequent $\alpha_m$ simply extend its first row.

\paragraph{Reversibility and termination.}
We show that each routing gate is injective on the configurations that reach it.
At the start of stage $j$ there are two possibilities.
An untouched input has $C=(i,\star)$, $\abs B\ge j$, $\Delta=0$ and $\ell\le i\le b$.
Every other branch has $C=\circ$ and $\abs B\le j$.
The initialization~\eqref{eq:initialize-lists} gives the first case.
An untouched input waits until $j=\abs B$, when its site lies in the interval and $V_\theta$ consumes it.
If the second rule applies, it increases $\abs B$ to $j+1$, so both remaining gates act as the identity.
On the other active branches the interval gate outputs a site or $\circ$, and $R_j^{\rm out}$ leaves $C=\circ$ with at most one new cell in $B$.
This proves the assertion for stage $j+1$.

Consequently, $\abs B=j+1$ and $C=\circ$ at the end of stage $j$ identify exactly the branches that appended a cell.
If its row is $r$, then $\Delta=\mathbf e_r$ identifies the third rule, $\Delta=0$ the fourth, and $\Delta=\mathbf e_h$ with $h\ne r$ the second.
Thus we can undo $R_j^{\rm out}$ and then apply $V_\theta^\dagger$.
At this point a removal site identifies the first rule uniquely, and $\abs B=j+1$ with $C=\circ$ identifies the second.
To restore a consumed input cell, we decrease its recorded entry by one and put it back at the front of $S$.
These inverse rules give a reversible circuit for each routing gate.
We compute the new configuration in blank registers, swap it with the old one and use the inverse to erase the old configuration by bitwise XOR.
The two computations may use arbitrary defaults off their respective domains.

If $\nu$ has $k$ tail cells, then~\eqref{eq:tail-counts} gives $\abs B+\abs S\in\{k,k+1\}$ between stages.
Thus a list $B$ of length $k+1$ has $S=\varnothing$ and $\Delta=\mathbf e_h$, so no further rule applies.
Every initial site is consumed by stage $k$, and every active branch either appends a cell or finishes.
Since $k\le n-1$, the stages $j=0,\ldots,n-1$ suffice.
At the end $B$ is the compressed output tableau, $S$ is empty and $C=\circ$.

\subsection{The interval gate}
\label{sec:compressed-interval}

The interval gate $V_\theta$ is a product of up to $d$ returns.
We implement it by $O(\log d)$ layers of gates, which is possible because consecutive returns share only the continuing coordinate.
We first reduce every return to a single rotation between $\circ$ and one site, and then merge these rotations pairwise along a binary tree.

\paragraph{One rotation per level.}
We order the coordinates of $A_m$ so that $\circ$ comes first.
On the input side it is followed by $\star$ and the sites that remove a tail cell, and on the output side by the sites that add a tail cell.
The input coordinate $\circ$ exists only if the last cell of the first row of $\alpha_m$ is removable.
This cell is removable for every $m>\ell$, because $\alpha_m$ is obtained from $\alpha_{m-1}$ by adding a cell to the first row.
If it is not removable for $m=\ell$, which includes the case $\alpha_1=\varnothing$, we extend $A_\ell$ by a fictitious input $\circ$ that is mapped to a dummy output site with amplitude $1$.
This input is never occupied, since a run entered on $\circ$ follows the fourth rule of~\eqref{eq:routes}, which leaves the first row removable.

Write the first row of $A_m$ as $(a_m,u_m^{\mathsf T})$, so that $a_m$ is the amplitude that stays on $\circ$, and let $s_m=\norm{u_m}=\sqrt{1-a_m^2}$.
The entry at $\star$ is positive by~\eqref{eq:star}, so $s_m>0$.
The coefficient $a_m$ is nonnegative by~\eqref{eq:return} when the first row is removable, and is zero for a fictitious input.
Choose an orthogonal matrix $U_m$ whose first column is $u_m/s_m$.
For example, reflect about the hyperplane perpendicular to $e_1+u_m/s_m$ and negate the first column.
Since $e_1$ labels $\star$, this normal vector has norm at least $\sqrt2$.
There is an orthogonal matrix $W_m$ such that
\begin{equation}
 A_m=(1\oplus W_m)\bigl(C(a_m)\oplus I\bigr)(1\oplus U_m^{\mathsf T}),
 \qquad C(a)=\begin{pmatrix}a&\sqrt{1-a^2}\\-\sqrt{1-a^2}&a\end{pmatrix}.
 \label{eq:plane}
\end{equation}
Indeed, the matrix $A_m(1\oplus U_m)(C(a_m)^{\mathsf T}\oplus I)$ is orthogonal and its first row is $(1,0,\ldots,0)$, so it has the form $1\oplus W_m$.
In~\eqref{eq:plane}, the matrix $U_m^{\mathsf T}$ acts on the input sites of level $m$, the rotation $C(a_m)$ couples $\circ$ to the first site of level $m$, and $W_m$ acts on the output sites of level $m$.
The site basis changes at level $m$ commute with the rotations at every other level because they fix $\circ$.
In the product $A_b\cdots A_\ell$ we can therefore apply all the matrices $U_m^{\mathsf T}$ first, then the rotations $C(a_\ell),\ldots,C(a_b)$ in this order, and finally all the matrices $W_m$.

\paragraph{Merging two rotations.}
Let $G(x)$ denote the rotation of the plane whose first column is the unit vector $x$.
Suppose that $C_L(a_L)$ couples $\circ$ to a site $L$ and that $C_R(a_R)$ couples $\circ$ to a different site $R$.
Both cosines lie in $[0,1]$, and we write $s_L,s_R$ for the nonnegative sines.
Let $s=\sqrt{1-a_L^2a_R^2}$.
For $s>0$, multiplying the two rotations in the coordinates $(\circ,L,R)$ gives
\begin{align}
 C_R(a_R)\,C_L(a_L)
  &=\bigl(1\oplus G(y)\bigr)\bigl(C(a_La_R)\oplus1\bigr)\bigl(1\oplus G(x)^{\mathsf T}\bigr),
 \label{eq:merge}\\
 x&=(a_Rs_L,s_R)/s,\qquad y=(s_L,a_Ls_R)/s.
 \label{eq:merge-vectors}
\end{align}
For $s=0$ both cosines equal one and we take $G(x)=G(y)=I$.
Thus two consecutive rotations amount to a single rotation between $\circ$ and the site $L$, preceded and followed by a rotation of the plane spanned by $L$ and $R$.
The cosine of the merged rotation is the product $a_La_R$ of the two cosines.
The site $L$ then represents the pair, and the step can be repeated.

\paragraph{Cosines of merged rotations.}
Merging the rotations of the levels $u,\ldots,v$ gives a rotation with cosine $a_{[u,v]}=a_ua_{u+1}\cdots a_v$.
Computing this product one factor at a time would undo the saving from the tree.
Instead, set $a_{[u,v]}=1$ for an empty interval and $a_{[u,v]}=0$ for an interval containing the fictitious input.
In every other case the first row of $\alpha_u$ is removable.
Extend the notation~\eqref{eq:interval-returns} to the predecessor $\alpha_{u-1}$ obtained by removing this cell and to the successor $\alpha_{v+1}$ obtained by extending the first row of $\alpha_v$.
Let $p_m=p(\alpha_m,\alpha_{m+1})$ be the first-row growth probability~\eqref{eq:growth}.
For $u\le m\le v$, the contents of the added and removed first-row cells differ by one, so~\eqref{eq:return} gives
\begin{equation}
 a_m^2=\frac{p_m}{p_{m-1}},\qquad
 a_{[u,v]}^2=\prod_{m=u}^v a_m^2=\frac{p_v}{p_{u-1}} .
 \label{eq:products}
\end{equation}
Thus two endpoint probabilities determine the rotation for the whole interval.
For an empty tail, $p_m=1/m$ and hence $a_{[2,d]}=1/\sqrt d$, in agreement with~\eqref{eq:first-letter}.

\begin{figure}[htbp]
\centering
\input{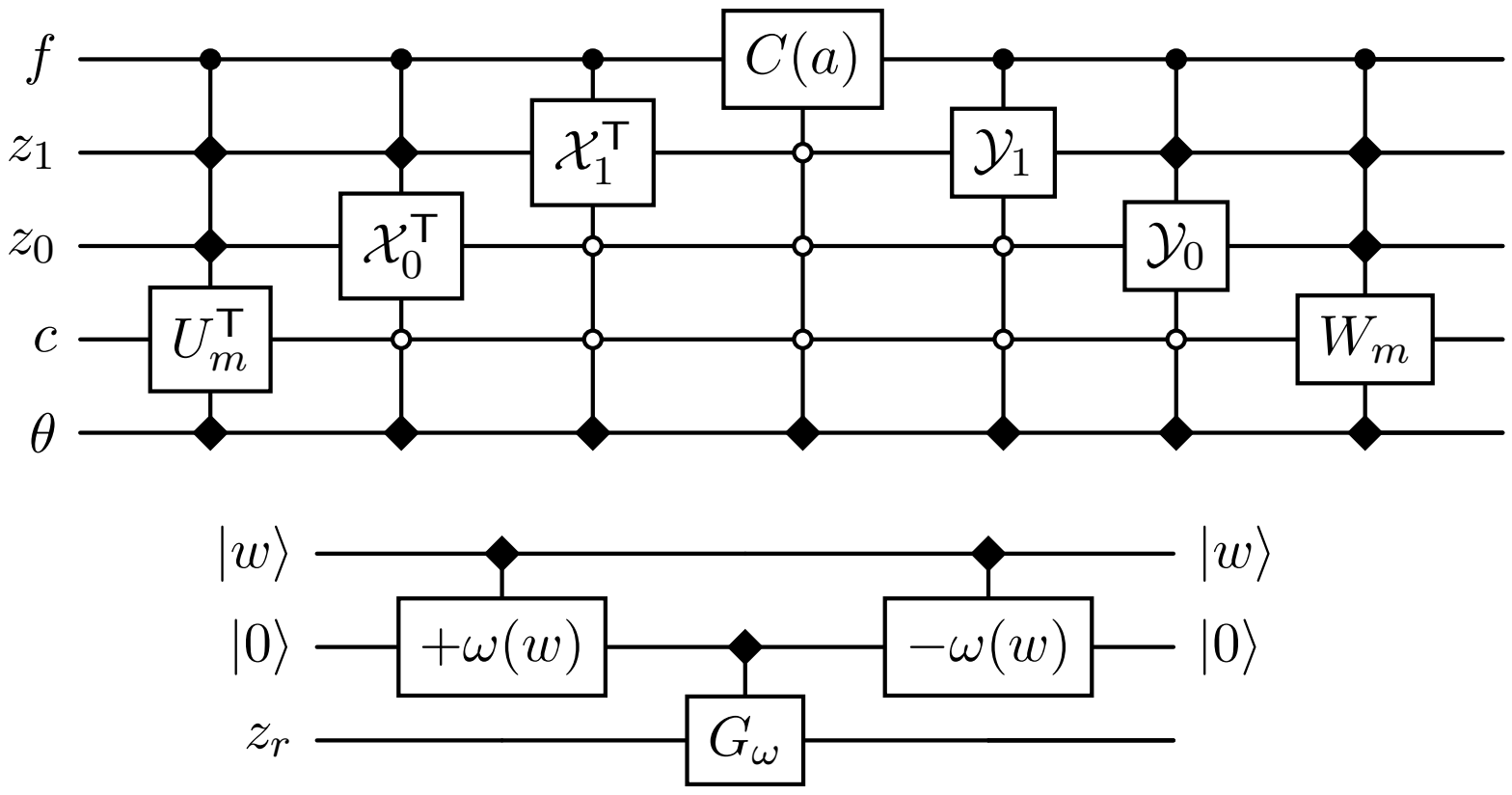}
\caption{Top: the interval gate $V_\theta$ for two address bits, on the encoding $(f,z,c)$ of the channel with $z=z_1z_0$.
The layers $U_m^{\mathsf T}$ and $W_m$ act on the sites of each level as in~\eqref{eq:plane}, the layers $\mathcal X_r^{\mathsf T}$ and $\mathcal Y_r$ apply the rotations $G(x)^{\mathsf T}$ and $G(y)$ of~\eqref{eq:merge}, and $C(a)$ is the merged rotation with $a=a_{[\ell,b]}$.
An open circle requires the value zero, a filled circle the value one, and a diamond selects the gate by the value on its wire.
Bottom: the implementation of one layer $\mathcal X_r^{\mathsf T}$ or $\mathcal Y_r$.
With $w$ denoting the controls of the layer, the angle $\omega(w)$ is computed into a blank register, the gate $G_\omega$ rotates the bit $z_r$ by this angle, and the angle is uncomputed.}
\label{fig:compressed-interval}
\end{figure}

\paragraph{The circuit.}
Inside the interval gate we encode the channel in three registers $(f,z,c)$.
The continuing coordinate is encoded as $(0,0,0)$ and a site of level $m$ as $(1,m-\ell,c)$.
The \emph{address} $z=m-\ell$ has $q=\lceil\log_2(d+1)\rceil$ bits.
To number the sites at level $m$, pair the input $\star$ with the output that adds a cell to row $2$, or with the dummy output if this cell is not addable.
Pair each removal from a tail row $r$ with the addition to row $r+1$.
This is a bijection because row $r$ ends in a removable cell exactly when the next row is shorter.
We number these pairs consecutively by $c$, starting with $c=0$ for $\star$ and continuing in increasing order of $r$.
This numbering omits the unused row labels padded by identities in the Lean formalization.
The gate acts as the identity on the unused addresses, which lie to the right of $b-\ell$.

The circuit has $2q+3$ layers (\cref{fig:compressed-interval}).
The first layer applies $U_m^{\mathsf T}$ to the register $c$, selected by the address, and the last layer applies $W_m$.
Between them, the rotations $C(a_m)$, which couple $\circ$ to the sites with $c=0$, are merged along a binary tree on the addresses.
At layer $r$ of the tree, the two sites to be merged have the addresses $(z_{>r},0,0^r)$ and $(z_{>r},1,0^r)$.
They differ in the bit $z_r$, and each of them represents a block of $2^r$ consecutive addresses.
The common high bits $z_{>r}$ determine the two blocks and hence, after clipping to $[\ell,b]$, the two intervals of levels whose cosines $a_L$ and $a_R$ enter~\eqref{eq:merge}.
The layer $\mathcal X_r^{\mathsf T}$ acts on the states with $f=1$, $c=0$ and $z_{<r}=0$.
It computes the angle of $G(x)^{\mathsf T}$ from~\eqref{eq:merge-vectors} and~\eqref{eq:products}, rotates the bit $z_r$ and uncomputes the angle.
This last step is possible because the angle depends only on the common high bits and the interval descriptor.
In this way it applies $G(x)^{\mathsf T}$ to all pairs of the layer simultaneously and leaves all other states unchanged.
The layer $\mathcal Y_r$ applies $G(y)$ in the same manner.
If the right block consists only of unused addresses, then $a_R=1$ and both rotations are the identity.
The circuit applies $\mathcal X_0^{\mathsf T},\ldots,\mathcal X_{q-1}^{\mathsf T}$, then the rotation $C(a_{[\ell,b]})$ to the bit $f$ on the states with $z=c=0$, and then $\mathcal Y_{q-1},\ldots,\mathcal Y_0$.
For example, with two address bits the layer $r=0$ pairs the address $00$ with $01$ and $10$ with $11$, and the layer $r=1$ pairs the two representatives $00$ and $10$.

\subsection{Gate count, depth and ancilla qubits}
\label{sec:compressed-cost}

The diagrams $\alpha_m$ have at most $n$ tail cells.
Their distinct positive tail row lengths sum to at most $n$, so, including the first row, they have $h=O(\sqrt{n+1})$ addable cells.
The routing gates and the lists of addable and removable cells are implemented by reversibly sorting, counting and moving the at most $n$ tail cells, with $\softO(n)$ gates.
For a given address, \cref{sec:cg-cost} gives all entries of $A_m$ with $O(h^2)$ arithmetic operations.
Computing $W_m$ from~\eqref{eq:plane} costs the same, since multiplying by $U_m$ is a rank-one update with a sign change, and $C(a_m)$ mixes only two columns.
We implement $U_m^{\mathsf T}$ and $W_m$ by the column reflections of \cref{sec:cg-cost}, with a temporary tag that separates the input code from the output code.
In every layer the address is a control of the arithmetic, so no gate loops over the $d$ levels.

\paragraph{Precision.}
Empty intervals and fictitious inputs are tested exactly.
In all other cases~\eqref{eq:products} gives $a_{[u,v]}^2\ge1/d$.
Moreover $1-a_{[u,v]}^2\ge1-a_v^2\ge p_v\ge1/d$, because the first row of $A_v$ is a unit vector whose entry at $\star$ is $\sqrt{p_v}$.
Every layer computes its ratios~\eqref{eq:products} directly from the endpoints of its intervals, and not from the results of earlier layers.
Since the growth probabilities are at least $1/d$, the sines in the denominators of~\eqref{eq:merge-vectors} are at least $1/\sqrt d$, and the pivots of the reflections are bounded from below, rounding errors grow by at most a factor polynomial in $n$ and $d$.
Hence $O(\log(2nd/\eps))$ bits of precision suffice to implement each layer with error $\eps/(n^2(2q+3))$, uniformly over its controls.

Each layer uses $\softO(n)$ gates and $\softO(n)$ ancilla qubits, including the computation of its angles and their uncomputation, and later layers reuse the ancilla qubits.
An interval gate has $2q+3$ layers, an induced transform has $n$ stages, and the second pass has $n$ gates $L_s$.
The circuit thus contains at most $n^2$ interval gates, whose errors add up to at most $\eps$.
Together with the $\softO(n^2)$ gates of the first pass, the circuit uses $\softO(n^3)$ gates and depth and $\softO(n)$ ancilla qubits.
This count proves the last row of \cref{tab:resources} and completes the proof of \cref{thm:main}.

\subsection{Coupling a single letter on compressed tableaux}
\label{sec:compressed-cg}

The compressed induced transform also gives a Clebsch--Gordan transform whose cost depends on the number of tail cells of $\lambda$ instead of $d$.
The only gate of \cref{fig:l-step} that is still missing on compressed tableaux is $\Eop_\lambda$, which the two-pass circuit avoids.
We obtain it from the Schur transform itself.

\begin{corollary}[Clebsch--Gordan transform on compressed tableaux]
\label{cor:compressed-cg}
Let $0\le K\le d-1$ and $0<\eps<1$.
There is a circuit, controlled by $\lambda$, that implements $\CGop^\lambda$ with error $\eps$ for all $\lambda\vdash d$ with $d-\lambda_1\le K$, using $\softO((K+1)^3)$ gates and depth and $\softO(K+1)$ ancilla qubits.
\end{corollary}

\begin{figure}[htbp]
\centering
\input{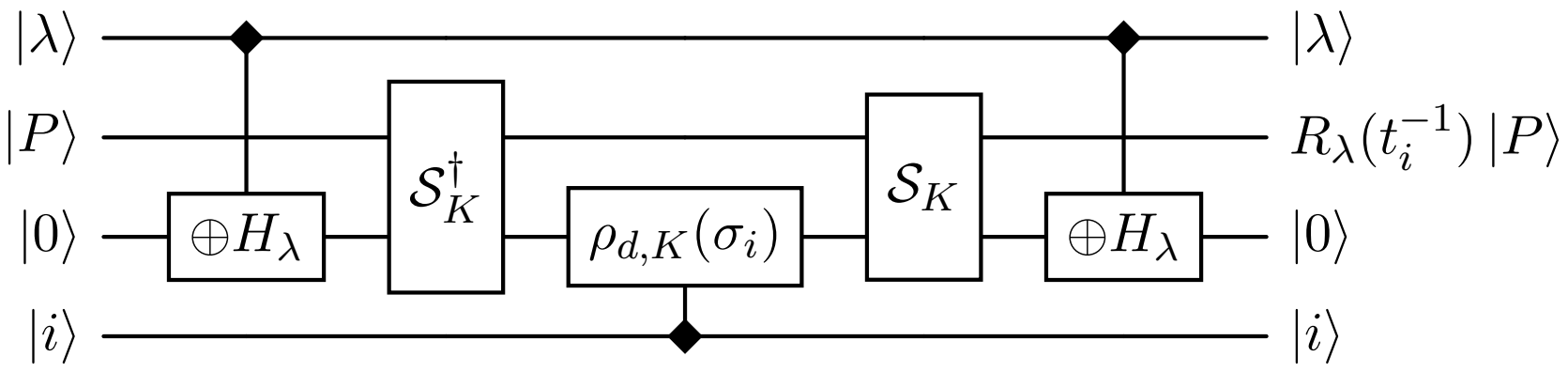}
\caption{The gate $\Eop_\lambda$ of \cref{fig:l-step} on compressed tableaux, as in the proof of \cref{cor:compressed-cg}.
The two gates $\oplus H_\lambda$, selected by $\lambda$, write and erase the records of the vacillating tableau $H_\lambda$.
Between the transforms $\mathcal S_K^\dagger$ and $\mathcal S_K$ the third wire holds $K$ letters, which are relabeled by $\sigma_i$.}
\label{fig:compressed-cycle}
\end{figure}

\begin{proof}
For $K=0$ the only shape is $(d)$, so $\Eop_\lambda$ is the identity and one stage suffices for induction.
Suppose $K\ge1$ and let $k=d-\lambda_1$.
Any vacillating tableau $H_\lambda$ of length $K$ and shape $\lambda$ will do.
For a reversible choice, we construct one as follows.
Its first $K-k$ steps remove and restore the last cell of the first row, and its last $k$ steps move one cell each from the first row to the tail, filling the tail of $\lambda$ row by row as in the proof of \cref{lem:shapes}.
Let $\mathcal S_K=\Sch^{(d,K)}$, implemented by the two-pass circuit~\eqref{eq:two-passes}.
Its inverse maps $\ket P\ket{H_\lambda}$ to a state of $K$ letters.
Since $\mathcal S_K$ maps the relabeling of the letters to the action on the tableau,
\begin{equation}
 \mathcal S_K\,\rho_{d,K}(\sigma_i)\,\mathcal S_K^\dagger\,\ket P\ket{H_\lambda}
   =\Rrep_\lambda(t_i^{-1})\ket P\ket{H_\lambda}.
 \label{eq:compressed-cycle}
\end{equation}
In particular, the label $H_\lambda$ is unchanged.
The circuit of \cref{fig:compressed-cycle} writes its records, applies $\mathcal S_K^\dagger$, relabels the $K$ letters by $\sigma_i$, applies $\mathcal S_K$ and erases the records using $\lambda$.
This implements $\Eop_\lambda$ even on a superposition of shapes.
After $\Split$ the prefix shape $\nu$ has at most $K$ tail cells, so one compressed induced transform with $K+1$ stages finishes the coupling.
Each of the transforms $\mathcal S_K$ and $\mathcal S_K^\dagger$ costs $\softO((K+1)^3)$ gates, and the induced transform costs $\softO((K+1)^2)$.
We implement each of the three with error $\eps/3$.
The inverse $\mathcal S_K^\dagger$ has the same error as $\mathcal S_K$ on the image of the ideal transform, by unitarity.
\end{proof}

\paragraph{The cascade with compressed gates.}
\Cref{cor:compressed-cg} also makes the cascade~\eqref{eq:cg-cascade} itself efficient for large alphabets, without the reordering~\eqref{eq:two-passes}.
For arbitrary shapes the corollary requires $K=d-1$, which gives only a bound polynomial in $d$.
Before step $s$ of the cascade, however, every shape that occurs satisfies $d-\lambda_1\le K_s=\min\{s-1,d-1\}$.
In step $s$ we therefore use the circuit of \cref{cor:compressed-cg} with $K=K_s$ on all branches, allow one more tail cell in the output, and apply $\Rec$ as in~\eqref{eq:row-record}.
Since $K_s+1\le\min\{n,d\}$, implementing each step with error $\eps/n$ gives total error at most $\eps$ with $\softO(n\min\{n,d\}^3)$ gates.
The transforms $\mathcal S_K$ in \cref{fig:compressed-cycle} are implemented by~\eqref{eq:two-passes} directly, so this cascade never calls itself.

\clearpage
\section{Clebsch--Gordan matrices for the three irreps of \texorpdfstring{$S_3$}{S3}}
\label{sec:cg-examples}

The three matrices below illustrate how the label $\nu$ distinguishes repeated copies of an irrep.
Under each input tableau $P$, the column headed $e_i=\ket i$ gives the image of $\ket P\ket i$.
Rows are labeled by the output tableau $Q$ and, when $Q$ occurs more than once, by the choice of $\nu$ in~\eqref{eq:cg-closed}.

\begingroup
\ytableausetup{smalltableaux,centertableaux,boxframe=0.4pt}
\newcommand{\cgTriv}{\ytableaushort{123}}
\newcommand{\cgSign}{\ytableaushort{1,2,3}}
\newcommand{\cgFirst}{\ytableaushort{13,2}}
\newcommand{\cgSecond}{\ytableaushort{12,3}}
\newcommand{\cgStrut}[1][32]{\vphantom{\vcenter{\hbox{\rule{0pt}{#1pt}}}}}
\setlength{\arraycolsep}{9pt}

The trivial and sign representations each have a unique intermediate diagram, $(2)$ and $(1,1)$, respectively.
In both cases the row with three equal entries picks out the invariant vector of the letter register.
\begin{equation}
  \begin{array}{c|ccc}
    \cgStrut\CGop^{(3)}
      & \multicolumn{3}{c}{\cgTriv} \\
    \cgStrut[16] & e_1 & e_2 & e_3 \\ \hline
    \cgStrut[34]\cgTriv
      & \dfrac{1}{\sqrt{3}} & \dfrac{1}{\sqrt{3}} & \dfrac{1}{\sqrt{3}} \\
    \cgStrut\cgFirst
      & -\dfrac{1}{\sqrt{2}} & \dfrac{1}{\sqrt{2}} & 0 \\
    \cgStrut\cgSecond
      & -\dfrac{1}{\sqrt{6}} & -\dfrac{1}{\sqrt{6}} & \sqrt{\dfrac{2}{3}}
  \end{array}
  \qquad
  \begin{array}{c|ccc}
    \cgStrut\CGop^{(1,1,1)}
      & \multicolumn{3}{c}{\cgSign} \\
    \cgStrut[16] & e_1 & e_2 & e_3 \\ \hline
    \cgStrut[34]\cgFirst
      & -\dfrac{1}{\sqrt{6}} & -\dfrac{1}{\sqrt{6}} & \sqrt{\dfrac{2}{3}} \\
    \cgStrut\cgSecond
      & \dfrac{1}{\sqrt{2}} & -\dfrac{1}{\sqrt{2}} & 0 \\
    \cgStrut\cgSign
      & \dfrac{1}{\sqrt{3}} & \dfrac{1}{\sqrt{3}} & \dfrac{1}{\sqrt{3}}
  \end{array}
  \label{eq:cg-trivial-sign}
\end{equation}

For the standard representation, $V_{(2,1)}\otimes\C^3\cong V_{(3)}\oplus V_{(2,1)}^{\oplus 2}\oplus V_{(1,1,1)}$.
Each tableau of shape $(2,1)$ now occurs twice.
The label $r$ gives the row from which we remove a cell of $(2,1)$, so $r=1$ means $\nu=(1,1)$ and $r=2$ means $\nu=(2)$.
\begin{equation}
  \begin{array}{c|ccc|ccc}
    \cgStrut[26]\CGop^{(2,1)}
      & \multicolumn{3}{c|}{\cgFirst}
      & \multicolumn{3}{c}{\cgSecond} \\
    \cgStrut[16] & e_1 & e_2 & e_3 & e_1 & e_2 & e_3 \\ \hline
    \cgStrut\cgTriv
      & -\dfrac{1}{2} & \dfrac{1}{2} & 0
      & -\dfrac{1}{2\sqrt{3}} & -\dfrac{1}{2\sqrt{3}} & \dfrac{1}{\sqrt{3}} \\
    \cgStrut\cgFirst\quad r=1
      & \dfrac{1}{2\sqrt{6}} & \dfrac{1}{2\sqrt{6}} & \sqrt{\dfrac{2}{3}}
      & -\dfrac{1}{2\sqrt{2}} & \dfrac{1}{2\sqrt{2}} & 0 \\
    \cgStrut\cgFirst\quad r=2
      & \sqrt{\dfrac{3}{8}} & \sqrt{\dfrac{3}{8}} & 0
      & \dfrac{1}{2\sqrt{2}} & -\dfrac{1}{2\sqrt{2}} & 0 \\
    \cgStrut\cgSecond\quad r=1
      & -\dfrac{1}{2\sqrt{2}} & \dfrac{1}{2\sqrt{2}} & 0
      & \sqrt{\dfrac{3}{8}} & \sqrt{\dfrac{3}{8}} & 0 \\
    \cgStrut\cgSecond\quad r=2
      & \dfrac{1}{2\sqrt{2}} & -\dfrac{1}{2\sqrt{2}} & 0
      & \dfrac{1}{2\sqrt{6}} & \dfrac{1}{2\sqrt{6}} & \sqrt{\dfrac{2}{3}} \\
    \cgStrut\cgSign
      & -\dfrac{1}{2\sqrt{3}} & -\dfrac{1}{2\sqrt{3}} & \dfrac{1}{\sqrt{3}}
      & \dfrac{1}{2} & -\dfrac{1}{2} & 0
  \end{array}
  \label{eq:cg-standard}
\end{equation}
\endgroup

Which linear combination of the two copies comes from the trivial summand of $\C^3$?
Let $\ket u=(e_1+e_2+e_3)/\sqrt3$.
Adding the three columns for either fixed $P$ and dividing by $\sqrt3$ gives
\begin{equation}
  \CGop^{(2,1)}\bigl(\ket P\ket u\bigr)
  =\ket P\,\frac{\ket{r=1}+\ket{r=2}}{\sqrt2}.
  \label{eq:cg-invariant-letter}
\end{equation}
The orthogonal combination $\ket v=(\ket{r=1}-\ket{r=2})/\sqrt2$ therefore selects the unique copy of $V_{(2,1)}$ in $V_{(2,1)}\otimes V_{(2,1)}$.
In the two-letter cascade, the two paths in $\ket v$ pass through $(2,1)$ after the first letter.
The third path passes through $(3)$ and has coefficient zero.
Thus for $W=V_{(2,1)}\otimes V_{(2,1)}$ the projector in~\eqref{eq:multiplicity-projector} is $M_{(2,1)}=\proj v$, of rank $g((2,1),(2,1),(2,1))=1$.

\clearpage
\section{Clebsch--Gordan matrices for the five irreps of \texorpdfstring{$S_4$}{S4}}
\label{sec:cg-examples-four}

As in \cref{sec:cg-examples}, the column labels are $P$ and $e_i$, and the row labels are $Q$ and, for repeated copies, the removal row $r$.

\begingroup
\ytableausetup{smalltableaux,centertableaux,boxframe=0.4pt}
\newcommand{\cgFourTab}[1]{\ytableaushort{#1}}
\newcommand{\cgFourSpace}[1]{\vphantom{\vcenter{\hbox{\rule{0pt}{#1pt}}}}}
\setlength{\arraycolsep}{4.5pt}
\setlength{\abovedisplayskip}{6pt}
\setlength{\belowdisplayskip}{6pt}

The trivial and sign representations have intermediate diagrams $(3)$ and $(1,1,1)$, respectively.
\begingroup
\small
\begin{equation}
  \begin{array}{c|cccc}
    \cgFourSpace{38}\CGop^{(4)}
      & \multicolumn{4}{c}{\cgFourTab{1234}} \\
    \cgFourSpace{16} & e_1 & e_2 & e_3 & e_4 \\ \hline
    \cgFourSpace{28}\cgFourTab{1234}
      & \dfrac{1}{2} & \dfrac{1}{2} & \dfrac{1}{2} & \dfrac{1}{2} \\
    \cgFourSpace{28}\cgFourTab{134,2}
      & -\dfrac{1}{\sqrt{2}} & \dfrac{1}{\sqrt{2}} & 0 & 0 \\
    \cgFourSpace{28}\cgFourTab{124,3}
      & -\dfrac{1}{\sqrt{6}} & -\dfrac{1}{\sqrt{6}} & \sqrt{\dfrac{2}{3}} & 0 \\
    \cgFourSpace{38}\cgFourTab{123,4}
      & -\dfrac{1}{2\sqrt{3}} & -\dfrac{1}{2\sqrt{3}} & -\dfrac{1}{2\sqrt{3}} & \dfrac{\sqrt{3}}{2}
  \end{array}
  \qquad
  \begin{array}{c|cccc}
    \cgFourSpace{38}\CGop^{(1,1,1,1)}
      & \multicolumn{4}{c}{\cgFourTab{1,2,3,4}} \\
    \cgFourSpace{16} & e_1 & e_2 & e_3 & e_4 \\ \hline
    \cgFourSpace{28}\cgFourTab{14,2,3}
      & -\dfrac{1}{2\sqrt{3}} & -\dfrac{1}{2\sqrt{3}} & -\dfrac{1}{2\sqrt{3}} & \dfrac{\sqrt{3}}{2} \\
    \cgFourSpace{28}\cgFourTab{13,2,4}
      & \dfrac{1}{\sqrt{6}} & \dfrac{1}{\sqrt{6}} & -\sqrt{\dfrac{2}{3}} & 0 \\
    \cgFourSpace{28}\cgFourTab{12,3,4}
      & -\dfrac{1}{\sqrt{2}} & \dfrac{1}{\sqrt{2}} & 0 & 0 \\
    \cgFourSpace{38}\cgFourTab{1,2,3,4}
      & \dfrac{1}{2} & \dfrac{1}{2} & \dfrac{1}{2} & \dfrac{1}{2}
  \end{array}
  \label{eq:cg-four-trivial-sign}
\end{equation}
\endgroup

For $(2,2)$ the only predecessor is $(2,1)$, with successors $(3,1)$, $(2,2)$ and $(2,1,1)$.
\begingroup
\small
\setlength{\arraycolsep}{9pt}
\begin{equation}
  \begin{array}{c|cccc|cccc}
    \cgFourSpace{23}\CGop^{(2,2)}
      & \multicolumn{4}{c|}{\cgFourTab{13,24}}
      & \multicolumn{4}{c}{\cgFourTab{12,34}} \\
    \cgFourSpace{16} & e_1 & e_2 & e_3 & e_4 & e_1 & e_2 & e_3 & e_4 \\ \hline
    \cgFourSpace{28}\cgFourTab{134,2}
      & 0 & 0 & -\sqrt{\dfrac{3}{8}} & \sqrt{\dfrac{3}{8}}
      & \dfrac{1}{2\sqrt{2}} & -\dfrac{1}{2\sqrt{2}} & 0 & 0 \\
    \cgFourSpace{24}\cgFourTab{124,3}
      & \dfrac{1}{2\sqrt{2}} & -\dfrac{1}{2\sqrt{2}} & 0 & 0
      & -\dfrac{1}{\sqrt{6}} & -\dfrac{1}{\sqrt{6}} & \dfrac{1}{2\sqrt{6}} & \sqrt{\dfrac{3}{8}} \\
    \cgFourSpace{24}\cgFourTab{123,4}
      & -\dfrac{1}{2} & \dfrac{1}{2} & 0 & 0
      & -\dfrac{1}{2\sqrt{3}} & -\dfrac{1}{2\sqrt{3}} & \dfrac{1}{\sqrt{3}} & 0 \\
    \cgFourSpace{24}\cgFourTab{13,24}
      & \dfrac{1}{2} & \dfrac{1}{2} & \dfrac{1}{2} & \dfrac{1}{2}
      & 0 & 0 & 0 & 0 \\
    \cgFourSpace{24}\cgFourTab{12,34}
      & 0 & 0 & 0 & 0
      & \dfrac{1}{2} & \dfrac{1}{2} & \dfrac{1}{2} & \dfrac{1}{2} \\
    \cgFourSpace{28}\cgFourTab{14,2,3}
      & \dfrac{1}{2\sqrt{3}} & \dfrac{1}{2\sqrt{3}} & -\dfrac{1}{\sqrt{3}} & 0
      & -\dfrac{1}{2} & \dfrac{1}{2} & 0 & 0 \\
    \cgFourSpace{28}\cgFourTab{13,2,4}
      & -\dfrac{1}{\sqrt{6}} & -\dfrac{1}{\sqrt{6}} & \dfrac{1}{2\sqrt{6}} & \sqrt{\dfrac{3}{8}}
      & -\dfrac{1}{2\sqrt{2}} & \dfrac{1}{2\sqrt{2}} & 0 & 0 \\
    \cgFourSpace{28}\cgFourTab{12,3,4}
      & -\dfrac{1}{2\sqrt{2}} & \dfrac{1}{2\sqrt{2}} & 0 & 0
      & 0 & 0 & -\sqrt{\dfrac{3}{8}} & \sqrt{\dfrac{3}{8}}
  \end{array}
  \label{eq:cg-four-square}
\end{equation}
\endgroup

For $(3,1)$ the rows $1$ and $2$ give $(2,1)$ and $(3)$, while for $(2,1,1)$ the rows $1$ and $3$ give $(1,1,1)$ and $(2,1)$.
The uniform letter $\ket u=d^{-1/2}\sum_{i=1}^d e_i$ selects these labels with unequal probabilities, by a formula valid for every $d$,
\begin{equation}
  \CGop^\lambda\bigl(\ket P\ket u\bigr)
  = \ket P\sum_{\nu\in B_{\lambda\lambda}}\sqrt{\frac{d_\nu}{d_\lambda}}\,\ket\nu .
  \label{eq:cg-four-uniform}
\end{equation}
Since $\ket u$ is invariant, each component is a scalar on $V_\lambda$ by Schur's lemma.
For $Q=P$ the squares in~\eqref{eq:cg-closed} sum to one over $P$ for each $i,T$.
The trace at $\nu$ is therefore $d^{-1/2}\sqrt{d_\lambda/(d\,d_\nu)}\,d\,d_\nu=\sqrt{d_\lambda d_\nu}$, giving~\eqref{eq:cg-four-uniform} after division by $d_\lambda$.
In both matrices below $\nu=(2,1)$ has probability $2/3$.

\clearpage
\small
\setlength{\arraycolsep}{4.2pt}
\begin{equation}
  \begin{array}{c|cccc|cccc|cccc}
    \cgFourSpace{22}\CGop^{(3,1)}
      & \multicolumn{4}{c|}{\cgFourTab{134,2}}
      & \multicolumn{4}{c|}{\cgFourTab{124,3}}
      & \multicolumn{4}{c}{\cgFourTab{123,4}} \\
    \cgFourSpace{16} & e_1 & e_2 & e_3 & e_4 & e_1 & e_2 & e_3 & e_4 & e_1 & e_2 & e_3 & e_4 \\ \hline
    \cgFourSpace{21}\cgFourTab{1234}
      & -\frac{\sqrt{6}}{6} & \frac{\sqrt{6}}{6} & 0 & 0
      & -\frac{\sqrt{2}}{6} & -\frac{\sqrt{2}}{6} & \frac{\sqrt{2}}{3} & 0
      & -\frac{1}{6} & -\frac{1}{6} & -\frac{1}{6} & \frac{1}{2} \\
    \cgFourSpace{21}\cgFourTab{134,2}\;r=1
      & \frac{\sqrt{6}}{12} & \frac{\sqrt{6}}{12} & \frac{\sqrt{6}}{4} & \frac{\sqrt{6}}{4}
      & -\frac{\sqrt{2}}{6} & \frac{\sqrt{2}}{6} & 0 & 0
      & -\frac{1}{6} & \frac{1}{6} & 0 & 0 \\
    \cgFourSpace{21}\cgFourTab{134,2}\;r=2
      & \frac{\sqrt{3}}{3} & \frac{\sqrt{3}}{3} & 0 & 0
      & \frac{1}{3} & -\frac{1}{3} & 0 & 0
      & \frac{\sqrt{2}}{6} & -\frac{\sqrt{2}}{6} & 0 & 0 \\
    \cgFourSpace{21}\cgFourTab{124,3}\;r=1
      & -\frac{\sqrt{2}}{6} & \frac{\sqrt{2}}{6} & 0 & 0
      & \frac{7\sqrt{6}}{36} & \frac{7\sqrt{6}}{36} & \frac{\sqrt{6}}{36} & \frac{\sqrt{6}}{4}
      & -\frac{\sqrt{3}}{18} & -\frac{\sqrt{3}}{18} & \frac{\sqrt{3}}{9} & 0 \\
    \cgFourSpace{21}\cgFourTab{124,3}\;r=2
      & \frac{1}{3} & -\frac{1}{3} & 0 & 0
      & \frac{\sqrt{3}}{9} & \frac{\sqrt{3}}{9} & \frac{4\sqrt{3}}{9} & 0
      & \frac{\sqrt{6}}{18} & \frac{\sqrt{6}}{18} & -\frac{\sqrt{6}}{9} & 0 \\
    \cgFourSpace{21}\cgFourTab{123,4}\;r=1
      & -\frac{1}{6} & \frac{1}{6} & 0 & 0
      & -\frac{\sqrt{3}}{18} & -\frac{\sqrt{3}}{18} & \frac{\sqrt{3}}{9} & 0
      & \frac{2\sqrt{6}}{9} & \frac{2\sqrt{6}}{9} & \frac{2\sqrt{6}}{9} & 0 \\
    \cgFourSpace{21}\cgFourTab{123,4}\;r=2
      & \frac{\sqrt{2}}{6} & -\frac{\sqrt{2}}{6} & 0 & 0
      & \frac{\sqrt{6}}{18} & \frac{\sqrt{6}}{18} & -\frac{\sqrt{6}}{9} & 0
      & \frac{\sqrt{3}}{18} & \frac{\sqrt{3}}{18} & \frac{\sqrt{3}}{18} & \frac{\sqrt{3}}{2} \\
    \cgFourSpace{21}\cgFourTab{13,24}
      & 0 & 0 & -\frac{1}{2} & \frac{1}{2}
      & \frac{\sqrt{3}}{6} & -\frac{\sqrt{3}}{6} & 0 & 0
      & -\frac{\sqrt{6}}{6} & \frac{\sqrt{6}}{6} & 0 & 0 \\
    \cgFourSpace{21}\cgFourTab{12,34}
      & \frac{\sqrt{3}}{6} & -\frac{\sqrt{3}}{6} & 0 & 0
      & -\frac{1}{3} & -\frac{1}{3} & \frac{1}{6} & \frac{1}{2}
      & -\frac{\sqrt{2}}{6} & -\frac{\sqrt{2}}{6} & \frac{\sqrt{2}}{3} & 0 \\
    \cgFourSpace{28}\cgFourTab{14,2,3}
      & -\frac{\sqrt{3}}{6} & -\frac{\sqrt{3}}{6} & \frac{\sqrt{3}}{3} & 0
      & \frac{1}{2} & -\frac{1}{2} & 0 & 0
      & 0 & 0 & 0 & 0 \\
    \cgFourSpace{28}\cgFourTab{13,2,4}
      & -\frac{\sqrt{6}}{12} & -\frac{\sqrt{6}}{12} & -\frac{\sqrt{6}}{12} & \frac{\sqrt{6}}{4}
      & 0 & 0 & 0 & 0
      & \frac{1}{2} & -\frac{1}{2} & 0 & 0 \\
    \cgFourSpace{28}\cgFourTab{12,3,4}
      & 0 & 0 & 0 & 0
      & -\frac{\sqrt{6}}{12} & -\frac{\sqrt{6}}{12} & -\frac{\sqrt{6}}{12} & \frac{\sqrt{6}}{4}
      & \frac{\sqrt{3}}{6} & \frac{\sqrt{3}}{6} & -\frac{\sqrt{3}}{3} & 0
  \end{array}
  \label{eq:cg-four-standard}
\end{equation}
\begin{equation}
  \begin{array}{c|cccc|cccc|cccc}
    \cgFourSpace{29}\CGop^{(2,1,1)}
      & \multicolumn{4}{c|}{\cgFourTab{14,2,3}}
      & \multicolumn{4}{c|}{\cgFourTab{13,2,4}}
      & \multicolumn{4}{c}{\cgFourTab{12,3,4}} \\
    \cgFourSpace{16} & e_1 & e_2 & e_3 & e_4 & e_1 & e_2 & e_3 & e_4 & e_1 & e_2 & e_3 & e_4 \\ \hline
    \cgFourSpace{21}\cgFourTab{134,2}
      & -\frac{\sqrt{3}}{6} & -\frac{\sqrt{3}}{6} & \frac{\sqrt{3}}{3} & 0
      & -\frac{\sqrt{6}}{12} & -\frac{\sqrt{6}}{12} & -\frac{\sqrt{6}}{12} & \frac{\sqrt{6}}{4}
      & 0 & 0 & 0 & 0 \\
    \cgFourSpace{21}\cgFourTab{124,3}
      & \frac{1}{2} & -\frac{1}{2} & 0 & 0
      & 0 & 0 & 0 & 0
      & -\frac{\sqrt{6}}{12} & -\frac{\sqrt{6}}{12} & -\frac{\sqrt{6}}{12} & \frac{\sqrt{6}}{4} \\
    \cgFourSpace{21}\cgFourTab{123,4}
      & 0 & 0 & 0 & 0
      & \frac{1}{2} & -\frac{1}{2} & 0 & 0
      & \frac{\sqrt{3}}{6} & \frac{\sqrt{3}}{6} & -\frac{\sqrt{3}}{3} & 0 \\
    \cgFourSpace{21}\cgFourTab{13,24}
      & \frac{\sqrt{2}}{6} & \frac{\sqrt{2}}{6} & -\frac{\sqrt{2}}{3} & 0
      & -\frac{1}{3} & -\frac{1}{3} & \frac{1}{6} & \frac{1}{2}
      & -\frac{\sqrt{3}}{6} & \frac{\sqrt{3}}{6} & 0 & 0 \\
    \cgFourSpace{21}\cgFourTab{12,34}
      & -\frac{\sqrt{6}}{6} & \frac{\sqrt{6}}{6} & 0 & 0
      & -\frac{\sqrt{3}}{6} & \frac{\sqrt{3}}{6} & 0 & 0
      & 0 & 0 & -\frac{1}{2} & \frac{1}{2} \\
    \cgFourSpace{28}\cgFourTab{14,2,3}\;r=1
      & \frac{\sqrt{3}}{18} & \frac{\sqrt{3}}{18} & \frac{\sqrt{3}}{18} & \frac{\sqrt{3}}{2}
      & -\frac{\sqrt{6}}{18} & -\frac{\sqrt{6}}{18} & \frac{\sqrt{6}}{9} & 0
      & \frac{\sqrt{2}}{6} & -\frac{\sqrt{2}}{6} & 0 & 0 \\
    \cgFourSpace{28}\cgFourTab{14,2,3}\;r=3
      & \frac{2\sqrt{6}}{9} & \frac{2\sqrt{6}}{9} & \frac{2\sqrt{6}}{9} & 0
      & \frac{\sqrt{3}}{18} & \frac{\sqrt{3}}{18} & -\frac{\sqrt{3}}{9} & 0
      & -\frac{1}{6} & \frac{1}{6} & 0 & 0 \\
    \cgFourSpace{28}\cgFourTab{13,2,4}\;r=1
      & -\frac{\sqrt{6}}{18} & -\frac{\sqrt{6}}{18} & \frac{\sqrt{6}}{9} & 0
      & \frac{\sqrt{3}}{9} & \frac{\sqrt{3}}{9} & \frac{4\sqrt{3}}{9} & 0
      & -\frac{1}{3} & \frac{1}{3} & 0 & 0 \\
    \cgFourSpace{28}\cgFourTab{13,2,4}\;r=3
      & \frac{\sqrt{3}}{18} & \frac{\sqrt{3}}{18} & -\frac{\sqrt{3}}{9} & 0
      & \frac{7\sqrt{6}}{36} & \frac{7\sqrt{6}}{36} & \frac{\sqrt{6}}{36} & \frac{\sqrt{6}}{4}
      & \frac{\sqrt{2}}{6} & -\frac{\sqrt{2}}{6} & 0 & 0 \\
    \cgFourSpace{28}\cgFourTab{12,3,4}\;r=1
      & \frac{\sqrt{2}}{6} & -\frac{\sqrt{2}}{6} & 0 & 0
      & -\frac{1}{3} & \frac{1}{3} & 0 & 0
      & \frac{\sqrt{3}}{3} & \frac{\sqrt{3}}{3} & 0 & 0 \\
    \cgFourSpace{28}\cgFourTab{12,3,4}\;r=3
      & -\frac{1}{6} & \frac{1}{6} & 0 & 0
      & \frac{\sqrt{2}}{6} & -\frac{\sqrt{2}}{6} & 0 & 0
      & \frac{\sqrt{6}}{12} & \frac{\sqrt{6}}{12} & \frac{\sqrt{6}}{4} & \frac{\sqrt{6}}{4} \\
    \cgFourSpace{37}\cgFourTab{1,2,3,4}
      & -\frac{1}{6} & -\frac{1}{6} & -\frac{1}{6} & \frac{1}{2}
      & \frac{\sqrt{2}}{6} & \frac{\sqrt{2}}{6} & -\frac{\sqrt{2}}{3} & 0
      & -\frac{\sqrt{6}}{6} & \frac{\sqrt{6}}{6} & 0 & 0
  \end{array}
  \label{eq:cg-four-hook}
\end{equation}
\endgroup

\end{document}